\pdfoutput=1  
\documentclass[twocolumn,iop,numberedappendix,appendixfloats,letterpaper]{openjournal}
\usepackage[utf8]{inputenc}
\usepackage[T1]{fontenc}
\usepackage{amsmath,amssymb}
\usepackage{graphicx}
\usepackage{natbib}
\usepackage[colorlinks,allcolors=blue]{hyperref}
\graphicspath{{./figures/}}

\newcommand{\RaggedR}{\raggedright\let\\\tabularnewline\hangindent=0.8em\hangafter=1\relax}

\makeatletter
\newenvironment{apptable}
  {\par\addvspace{\medskipamount}\noindent\begin{minipage}{\textwidth}\def\@captype{table}\centering\table@hook}
  {\end{minipage}\par\addvspace{\medskipamount}}
\makeatother

\makeatletter
\def\frontmatter@title@below{\vspace*{-1.4\baselineskip}}
\makeatother

\def\ApjSectionpenalty{10000}

\newcommand{\dg}{\ensuremath{^\circ}}
\newcommand{\masq}{mag\,arcsec$^{-2}$}
\newcommand{\sten}{S$_{10}$}
\newcommand{\msq}{m$^{2}$}

\begin{document}
\journalinfo{Preprint, not peer reviewed}
\submitted{Version of 10 December 2026; not submitted to a journal}

\shorttitle{Naked-eye visibility of the Starmind constellation}
\shortauthors{Pallotta}
\title{One million satellites in the night sky: a physical simulation of the naked-eye visibility of the Starmind constellation}
\author{Pedro Pallotta$^{\star}$}
\affiliation{Space Orbit, Brazil}
\thanks{$^\star$ E-mail: \nolinkurl{pallottapedro@gmail.com}}

\begin{abstract}
This work estimates how many of the up to 1,000,000 satellites of the Starmind constellation would be visible to the naked eye from a dark tropical site, with no brightness mitigation. A simulation computes, for each satellite, its position, the brightness of its surfaces (published dimensions and assumed reflectances), the Earth's shadow, and the sky background, which sets the limiting magnitude in each direction. The constellation is divided in proportion to the per-shell maxima filed by SpaceX, in three scenarios for the unpublished local time of the Sun-synchronous planes. At the zenith, the simulated sky is within 0.3 mag of twilight measurements; applied to 1,173 observations of Starlink satellites, the reflection law predicts magnitudes 0.65 mag too bright on average. At Chapada dos Veadeiros (Brazil), 56 minutes after sunset, 13 to 35 thousand satellites are visible with 1,000,000 in orbit, depending on the configuration of the planes (21 thousand in the reference scenario, which assumes perfect pointing), and 1.0 to 2.2 thousand with 100,000. Adding pessimistic and optimistic combinations of the other assumptions, the count goes from 6 to 75 thousand; the light transmitted through the solar array, the radiator orientation, the brightness of the bus and the position of the orbital planes matter most. Satellites are visible for 2 h 20 min at each end of the night. In the reference scenario they outnumber the stars visible by the same criterion 24 to 1, and the light they scatter in the atmosphere hides 14 to 25 per cent of those stars. The full constellation would place thousands to tens of thousands of naked-eye satellites in the sky.
\end{abstract}

\maketitle

\section{Introduction}\label{sec:intro}

On 25 November 2026 the United States Federal Communications Commission (FCC) authorised, in part and with conditions, SpaceX's Starmind constellation: up to 1,000,000 satellites operating as data centres in low Earth orbit, with deployment milestones of 100,000 satellites by 2035, 500,000 by 2038 and 1,000,000 by 2040; the shells above 600~km depend on later approval of the disposal plan \citep{fcc2026}. Each satellite, which SpaceX designates AI1, has a span of 75~m, a height of 30~m, a 210~kW solar array and a 160~\msq{} radiator \citep{spacex2026}.

A satellite in low Earth orbit is visible from the ground when it reflects sunlight towards an observer who is already in darkness, which happens at the beginning and at the end of the night. Whether it is perceived by the naked eye depends on three things: the light that reaches it, the light that its surfaces return towards the observer, and the brightness of the sky background in that direction. With hundreds of thousands of satellites, their light scattered by the atmosphere also brightens that background.

The effect of large constellations on the sky has been studied since the first Starlink launches. \citet{mcdowell2020} and \citet{hainaut2020} estimated how many satellites are above the horizon and sunlit as a function of latitude, season and time of night, and the effect on astronomical observations; \citet{bassa2022} extended that analysis with analytical simulations. \citet{lawler2022} predicted the visibility of 65,000 satellites and concluded that latitudes near 50\dg{} would be the most affected. \citet{kocifaj2021} and \citet{barentine2023} treated the diffuse brightness, the summed light of objects that are not seen individually. \citet{fankhauser2023} modelled the brightness of Starlink satellites with laboratory-measured bidirectional reflectance distribution functions (BRDFs) and earthshine.

In 2026 at least three studies addressed constellations of orbital data centres, the class to which Starmind belongs. \citet{boley2026} simulated about 1.2 million SpaceX satellites, each a Lambertian sphere with an area--albedo product of 160~\msq{}, and found about 100,000 satellites brighter than magnitude 6 at 18:00 local solar time, at latitude 30\dg{} in winter, compared with 1,700 stars counted with the same extinction. \citet{jangid2026} used measured BRDFs, with the array pointed 20\dg{} away from the Sun, to assess the effect of about one million satellites on the Vera C. Rubin Observatory, and found an increase in sky brightness of more than 1,000 per cent near twilight. \citet{hainaut2026} showed that, if these satellites had magnitude 5 at a range of 550~km, about 2,000 would be brighter than $V=7$, the limit that work takes for the naked eye, one hour after sunset, and concluded that even with magnitude-7 satellites the total population should stay below about 100,000 to limit the losses in observations.

The question of how many satellites would be visible therefore already has published answers, and they differ by a factor of about 50, with different brightness models and magnitude cuts. The two studies that count visible satellites decide what is visible with a fixed magnitude cut, without computing the sky background in each direction. None of the three uses the published dimensions and layout of the AI1: \citet{boley2026} describe the satellite as a sphere; \citet{hainaut2026}, as an object of standard magnitude whose brightness varies only with range; and \citet{jangid2026}, as a scaled-up Starlink of three surfaces with laboratory-measured BRDFs. The two studies that compute the brightness from a model of the satellite consider direct sunlight only, without earthshine, and treat the Earth's shadow as a cylinder, without penumbra.

This work makes an independent estimate, guided by three questions: (i) how many Starmind satellites would be visible to the naked eye at the same time, from a dark site, at each milestone of the constellation; (ii) how they are distributed over the sky; and (iii) for how much of the night they remain visible. Relative to the studies above, it adds four elements. First, the limiting magnitude is computed in each direction from the sky background, which includes twilight and the light of the satellites themselves scattered by the atmosphere. Second, the satellite is described by the published geometry of the AI1 rather than by a generic shape: the array and the radiator follow the dimensions and the layout released by SpaceX, and the bus has assumed dimensions; each surface has its own reflection law and orientation, and the calculation includes the earthshine reflected by the satellite; the reflectances and the pointing, which are not published, are assumptions (Appendix~\ref{app:assumptions}). Third, the constellation is divided in proportion to the per-shell maxima and follows the planes per sub-shell filed by SpaceX, in three scenarios for the local time of the ascending node of the Sun-synchronous planes, and the difference from the closest published estimate is decomposed factor by factor. Fourth, the observer is at a dark tropical site, in Brazil.

The answers come from a numerical simulation. Each step is computed from physical models and published data; where no data exist, a declared assumption is adopted (Appendix~\ref{app:assumptions}), and no count was adjusted after being computed. The same calculation produces the images and the counts, so that one cannot diverge from the other. No brightness mitigation is considered. The observer is at the Chapada dos Veadeiros, in the state of Goi\'as, central Brazil (hereafter `the site'), on new-moon nights.

Section~\ref{sec:methods} describes the model, Section~\ref{sec:validation} compares the simulated sky and the reflectance model with measurements and tests the calculation of scattered light, Section~\ref{sec:results} presents the results, Section~\ref{sec:discussion} compares them with the literature and discusses the uncertainties and limitations, and Section~\ref{sec:conclusions} concludes.

\section{Methods}\label{sec:methods}

For each satellite, at each instant, the simulation follows sunlight to the observer's eye. The light passes through the atmosphere at grazing incidence before reaching the satellite (Section~\ref{sec:shadow}), is reflected by its surfaces together with the light received from the sunlit Earth (earthshine; Section~\ref{sec:photometry}), and passes through the atmosphere again on the way to the observer (Section~\ref{sec:atmosphere}). The brightness that reaches the eye is then compared with the naked-eye limiting magnitude, which depends on the sky background in that direction (Section~\ref{sec:observer}).

\subsection{Constellation and orbits}\label{sec:constellation}

The satellites occupy the six orbital shells of FCC order DA~26-1273 \citep{fcc2026}, listed in Table~\ref{tab:shells}. The order gives the altitude and inclination of each shell and refers to a letter from SpaceX to the FCC \citep{tenge2026}, from which the table is taken. In the letter each shell is a group of 10 to 25 sub-shells at nearby altitudes, and the table also gives the number of orbital planes per sub-shell and the maximum number of satellites per shell. Here a shell is one of the six rows of Table~\ref{tab:shells}, a sub-shell is each nominal altitude within a shell, and a plane is each orbital plane of a sub-shell.

\begin{table*}
\centering
\caption{Orbital shells of the Starmind constellation in the FCC order and in the SpaceX letter, and satellites per shell in the model. Altitude and inclination appear in both documents; sub-shells, planes and maxima only in the letter. The maxima add up to 1,198,120, whereas the authorised total is 1,000,000. The last two columns are from this work.}
\label{tab:shells}
\begin{tabular}{ccccrrrl}
\hline
Shell & Altitude & Inclination & Sub-shells & Planes per & Maximum & Satellites & Orbital plane relative to the Sun \\
 & (km) & (deg) & & sub-shell & satellites & in the model & \\
\hline
1 & 550--568 & 26--32 & 10 & 30 & 99,900 & 83,414 & nodes at all longitudes \\
2 & 565--585 & 97.7 & 10 & 2 & 99,980 & 83,414 & Sun-synchronous: fixed local time \\
3 & 686--718 & 30 & 25 & 30 & 249,750 & 206,411 & nodes at all longitudes \\
4 & 707--744 & 97.2 & 22 & 2 & 244,860 & 206,411 & not Sun-synchronous: drifts about $-3.1$~h~yr$^{-1}$ \\
5 & 946--978 & 30 & 25 & 30 & 249,750 & 210,175 & nodes at all longitudes \\
6 & 967--1,002 & 99.4 & 22 & 2 & 253,880 & 210,175 & Sun-synchronous: fixed local time \\
\hline
\end{tabular}
\end{table*}

The maxima in the letter add up to 1,198,120 satellites for an authorised total of 1,000,000, and the letter does not say how the total is divided among the shells. Here it is divided in proportion to the maxima, by altitude band: 16.7 per cent below 600~km, 41.3 per cent between 686 and 744~km and 42.0 per cent between 946 and 1,002~km, with half of each band at each inclination. No shell exceeds its maximum. Shells are filled from the lowest upwards, at a constant rate between milestones.

The orbits are circular. The oblateness of the Earth, represented by the $J_2$ term of the gravity field, makes each orbital plane precess about the polar axis at the rate
\begin{equation}\label{eq:j2}
\dot{\Omega} = -\frac{3}{2}\, J_2 \left(\frac{R_\oplus}{a}\right)^{2} n \cos i ,
\end{equation}
where $\Omega$ is the longitude of the ascending node, $R_\oplus$ the equatorial radius of the Earth, $a$ the orbital radius, $n$ the mean motion and $i$ the inclination. In the Sun-synchronous shells this precession follows the mean motion of the Sun, 360\dg{} per year, and the plane keeps its mean solar time. That time is specified by the local time of the ascending node (LTAN), called here the local time of the plane. Relative to the true Sun, the plane runs up to 16 minutes ahead or behind over the year, through the equation of time, which affects the counts (Section~\ref{sec:shells}). The simulation uses the exact Sun-synchronous inclination for the altitude of each satellite, within 0.1\dg{} of the nominal value of the shell.

Shell~4 is the exception. Between 707 and 744~km the Sun-synchronous inclination ranges from 98.2\dg{} to 98.4\dg; with the 97.2\dg{} given in the order and in the letter, equation~(\ref{eq:j2}) gives 313\dg{} per year, and the local time of the planes falls behind by about 3.1 hours per year. The value of 97.2\dg{} is Sun-synchronous only at 446~km, below all the shells, whereas the values for shells 2 and 6 are those of the middle of each band. It is therefore probably a one-digit slip for 98.2\dg; both documents, however, give 97.2\dg, and the order describes the constellation as having 30\dg{} and Sun-synchronous inclinations. Both readings are treated in this work. In the reference one, which follows the value as written, the satellites of this shell are launched at the same local times as shells 2 and 6 and each drifts from its own launch date; by 2040 the nodes are spread over almost all local times, which is equivalent to planes created throughout the deployment. In the other reading the shell receives the Sun-synchronous inclination of its altitude. A third case, in which the shell drifts as whole planes, all at the same position relative to the Sun, shows how much the count depends on the epoch (Section~\ref{sec:sensitivity}, \emph{Constellation}).

Neither the order nor the letter gives the local time of the planes of shells 2, 4 and 6, or the tolerance on the ascending node. The letter gives two planes per sub-shell, and \citet{spacex2026} cites continuous solar power in Sun-synchronous orbit, which requires planes close to the terminator. At a given altitude there are two Sun-synchronous planes on the terminator: one with the ascending node at 06:00 local time and one at 18:00. Three scenarios for the planes (hereafter plane scenarios) represent possible readings and are shown side by side in the results:
\begin{enumerate}
\item nodes within $\pm10\dg$, the reference scenario: two planes per sub-shell, with ascending nodes at 06:00 and 18:00 and an offset specific to each plane, uniform within $\pm10\dg$ ($\pm40$~min), the same spread adopted by \citet{boley2026};
\item exact nodes: the same planes, with the ascending node exactly at 06:00 and 18:00;
\item all at 18:00: one plane per satellite, with the ascending node at 18:00 and a Gaussian spread of 45~min standard deviation. This scenario does not have the two planes per sub-shell of the letter and is the most favourable to visibility.
\end{enumerate}
In shells 1, 3 and 5 the nodes are spread over all longitudes. The constellation is generated from a fixed seed. Each satellite receives its own altitude, inclination, plane, initial position and launch date, and its elements are propagated to the instant of each simulated scene (Section~\ref{sec:scenarios}). The satellites are not evenly spaced: the altitude, within the range of the shell, and the position along the orbit are drawn at random, as is the longitude of the node in shells 1, 3 and 5. In an operating constellation the positions in each plane would be controlled, but the spacing is not published. The count depends on how many satellites there are in each region of the sky, not on the position of each one: with six different draws it varies by about 2 per cent with the full constellation (Section~\ref{sec:latitude}). The positions of the Sun and the Moon come from ephemerides for the date, the rotation of the Earth follows Greenwich mean sidereal time, and the stars are precessed from J2000 to the date.

\subsection{Satellite geometry and photometry}\label{sec:photometry}

The brightness of each satellite is the sum of the light that each surface of the AI1 reflects towards the observer. \citet{spacex2026} publishes the following figures: a span of 75~m and a height of 30~m when deployed; a 210~kW solar array with a power density of 250~W~m$^{-2}$; a 160~\msq{} deployable liquid radiator; and a computing load of up to 250~kW peak and 175~kW average. The array area is not published; here it is the power divided by the power density, 840~\msq. In the images published by \citet{spacex2026} the satellite has two solar-array wings, a central bus, and the radiator, a vertical plate perpendicular to the wings.

\begin{figure}
\centering
\includegraphics[width=\columnwidth]{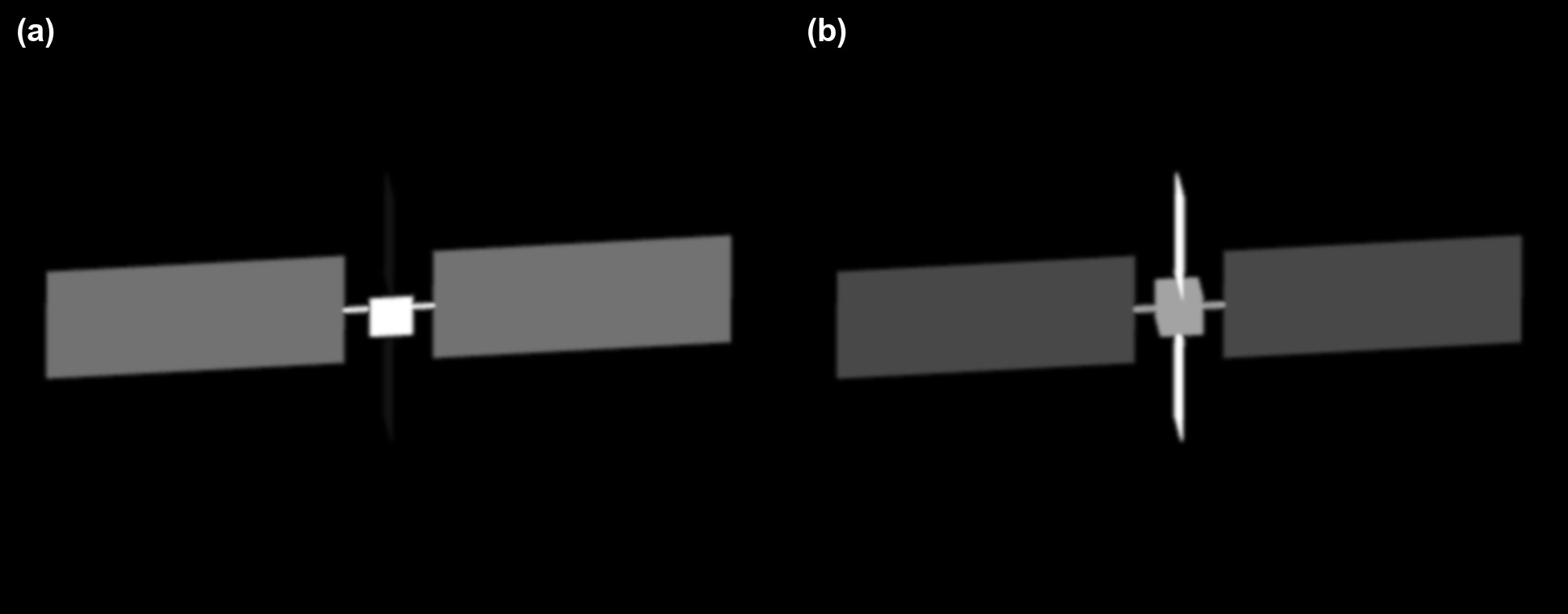}
\caption{Model of the AI1 in the simulation: (a) computed brightness; (b) albedo of each surface. The satellite is rendered from a viewpoint 52~km away, with a field of view of 0.21\dg. In (a) the brightness is on a linear scale with gamma correction, normalised to the brightest surface: the bus (albedo 0.3, direct Sun) is about 6 times brighter than the array (albedo 0.05, direct Sun), and the array is 52 times brighter than the radiator (albedo 0.8, earthshine only). In (b) the same surfaces are shown under uniform illumination.}
\label{fig:model}
\end{figure}

The geometric model follows that layout, with proportions taken from the published figures: two wings of $32.5 \times 12.9$~m, a radiator in two plates of $12.75 \times 6.3$~m above and below the bus, and a cubic bus of 4.5~m, connected to the wings by struts. This geometric model is used only to render Fig.~\ref{fig:model}, which shows a satellite at close range; the counts use the point-source photometry of Table~\ref{tab:surfaces}, in which the bus is a diffuse sphere with a mean cross-section of 30~\msq. Figure~\ref{fig:model} shows the model as it appears in the simulation and, beside it, the albedo of each surface. The brightness of a surface is the product of its albedo and the light it receives: the array is dark but faces the Sun; the radiator is bright but edge-on to the Sun and receives only earthshine, which on its faces, in the geometry of Fig.~\ref{fig:model}, amounts to about 0.1 per cent of direct sunlight. The radiator, the surface with the highest albedo, is therefore the darkest in the image.

The reflectances have not been published. Table~\ref{tab:surfaces} lists the adopted values, from equivalent materials, and the light source of each surface.

\begin{table}
\centering
\caption{Surfaces of the AI1 considered in the brightness calculation. The radiator area is published and the array area follows from the published power and power density; the other quantities are assumptions (Appendix~\ref{app:assumptions}). $F_0$ is the normal-incidence reflectance of the glass, and the spread is the arctangent of the rms slope of the Beckmann distribution.}
\label{tab:surfaces}
\begin{tabular}{p{1.55cm}rp{2.6cm}p{2.0cm}}
\hline
\RaggedR Surface & Area & \RaggedR Reflection & \RaggedR Light source \\
 & (\msq) & & \\
\hline
\RaggedR Array, cell side & 840 & \RaggedR diffuse, albedo 0.05 & \RaggedR Sun and earthshine \\
\RaggedR Array, cover glass & 840 & \RaggedR specular: Fresnel, $F_0=0.02$; Beckmann, 1.4\dg{} spread & \RaggedR Sun and reflected Earth \\
\RaggedR Array, rear side & 840 & \RaggedR diffuse, albedo 0.2 & \RaggedR earthshine \\
\RaggedR Bus & 30$^{a}$ & \RaggedR diffuse sphere, albedo 0.3 & \RaggedR Sun and earthshine \\
\RaggedR Radiator & 160 & \RaggedR diffuse, albedo 0.8, two faces & \RaggedR earthshine (edge-on to the Sun) \\
\hline
\multicolumn{4}{l}{$^{a}$ Mean cross-section.}
\end{tabular}
\end{table}

The array keeps its cell side turned to the Sun. In this geometry the intensity reflected by each surface depends on the phase angle $\alpha$, the angle between the Sun and the observer as seen from the satellite:
\begin{equation}\label{eq:panel}
I_{\rm array} = \frac{\rho_{\rm a} A_{\rm a}}{\pi}\,\max(\cos\alpha,\,0) ,
\end{equation}
\begin{equation}\label{eq:glass}
I_{\rm glass} = \frac{A_{\rm a}\, F(\alpha)\, D(\alpha)}{4} ,
\end{equation}
\begin{equation}\label{eq:bus}
I_{\rm bus} = \frac{\rho_{\rm b} A_{\rm b}}{\pi}\,\Phi_{\rm L}(\alpha) ,
\end{equation}
where $I$ is the reflected intensity per unit incident irradiance, in m$^2$\,sr$^{-1}$, $\rho$ is the albedo and $A$ the area of each surface, with subscript a for the array and b for the bus; $A_{\rm b}$ is the cross-section of the bus. In the glass term, $F$ and $D$ are evaluated at the half-vector between the directions of the Sun and of the observer, which makes an angle $\alpha/2$ with the array normal. The factor $F$ is the Fresnel reflectance of the glass in the Schlick approximation, $F=F_0+(1-F_0)[1-\cos(\alpha/2)]^5$, with normal-incidence reflectance $F_0$, and $D=\exp[-\tan^2(\alpha/2)/m^2]/[\pi m^2\cos^4(\alpha/2)]$ is the Beckmann distribution of the slopes of the glass, with rms slope $m=0.025$. There is no facet-shadowing term, and the solar disc is not convolved. The function $\Phi_{\rm L}(\alpha) = (2/3\pi)[\sin\alpha + (\pi-\alpha)\cos\alpha]$ is the phase function of a Lambertian sphere, which equals 2/3 at $\alpha=0$.

Equation~(\ref{eq:panel}) has an important consequence for Section~\ref{sec:results}: the array contributes only when the observer sees its front ($\cos\alpha>0$), that is, when the satellite is in the half of the sky opposite the Sun (phase angle below 90\dg). The glint from the glass (equation~\ref{eq:glass}) returns towards the Sun itself and appears only at phase angles of a few degrees, that is, on satellites within a few degrees of the antisolar point. For an observer on the ground almost all of that region of the sky is in the Earth's shadow, and the glint reaches only satellites near the edge of the shadow. The adopted angular spread of the glint, $\arctan m$, is 1.4\dg. Two references place this value: the solar disc, 0.53\dg{} across, is the lower limit of the width of the glint, and the laboratory-measured BRDF of the Starlink solar array, at 1\dg{} resolution, does not resolve the specular peak \citep{fankhauser2023}, which indicates an intrinsic width of the glass below 1\dg. The margin above these two values allows for the flatness of the wing, which is not published.

The sunlit part of the Earth seen by the satellite also illuminates it. This earthshine is the vector flux $\mathbf{M}$, the integral of the ground radiance times the direction of arrival over the sunlit part of the visible cap. The Earth is treated as a diffuse surface of albedo 0.30, with no atmosphere or clouds: the radiance of each ground point is $0.30/\pi$ times the solar irradiance and the cosine of the solar zenith angle at that point. $\mathbf{M}$ is tabulated as a function of the altitude of the satellite and of the solar elevation at the sub-satellite point. Each flat surface responds with $\rho A/\pi$ times the component of $\mathbf{M}$ along its normal and the cosine of the viewing angle, and the bus with equation~(\ref{eq:bus}) applied to the modulus and direction of $\mathbf{M}$. The earthshine illuminates the bus, the cell side and rear side of the array, and the radiator, and is also reflected by the glass. For the radiator, a vertical plate, the view factor between a sphere and a plate is used. At dusk the visible satellites are near the terminator, and their bus receives as earthshine 1 to 5 per cent of the direct solar flux.

The illuminance at the observer combines all terms:
\begin{equation}\label{eq:illum}
E = E_\odot\, \frac{\left(T_{\rm s}\, I_\odot + I_\oplus\right) T_{\rm v}}{d^{2}} ,
\end{equation}
where $E_\odot$ is the solar illuminance ($V=-26.74$), $T_{\rm s}$ the fraction of sunlight that reaches the satellite (Section~\ref{sec:shadow}), $I_\odot$ the sum of equations~(\ref{eq:panel}) to (\ref{eq:bus}), $I_\oplus$ the corresponding intensity due to earthshine (described above), $T_{\rm v}$ the transmittance of the atmosphere between the satellite and the observer (Section~\ref{sec:atmosphere}) and $d$ the range.

\subsection{Earth's shadow}\label{sec:shadow}

A satellite reflects sunlight only while it is outside the Earth's shadow, and the edge of that shadow is not sharp. For each point of the solar disc, the ray that reaches the satellite crosses the atmosphere at some minimum height, and the atmosphere acts on it in three ways: it bends the ray towards the Earth by refraction (1.03\dg{} for a ray grazing the ground, 0.09\dg{} at 20~km; the refraction is integrated along a straight ray, and the full bending integral gives about 1.10\dg{} for the grazing ray, a difference with no effect on the counts); it weakens and reddens it, by the extinction processes of Section~\ref{sec:atmosphere}; and it dilutes the beam, because neighbouring rays are bent by different angles. The refractivity of air follows \citet{edlen1966} and is proportional to density. The fraction $T_{\rm s}$ in equation~(\ref{eq:illum}) is the integral of these three effects over the solar disc, with the exact area of each strip of the disc and linear limb darkening with coefficient 0.6.

In the geometric shadow cone, without atmosphere, the light goes from 0 to 100 per cent while the centre of the Sun rises from 0.27\dg{} below to 0.27\dg{} above the limb, a penumbra 34~km wide at an altitude of 1,000~km. With the atmosphere the transition extends over about 120~km; in green light, half of the light arrives only with the centre of the Sun 0.47\dg{} above the limb, so the effective shadow is about 30~km larger than the geometric one, while refraction carries faint, reddened light up to 1\dg{} into the geometric shadow. The effect on the counts is small: in the 2040 dusk scene about 2,000 of the 93,000 satellites above the horizon are in the transition zone. Refraction enters only the light that illuminates the satellites; the apparent positions of the Sun and the stars are not corrected for it.

\subsection{Atmosphere and sky background}\label{sec:atmosphere}

The sky background sets the faintest satellite that the eye can perceive (Section~\ref{sec:observer}), and is therefore computed with the same level of detail as the brightness of the satellites.

The atmosphere has three components. Scattering by air molecules follows the Rayleigh law, with the optical depth of \citet{bodhaine1999} and the density of the standard atmosphere \citep{ussa1976}, tabulated up to 100~km. Aerosol scattering follows Mie theory, with a single-scattering albedo of 0.91, a spectral dependence $\lambda^{-1.3}$, a scale height of 1.5~km and the phase function $P(\theta)=(3/8\pi)(1-g^2)(1+\cos^2\theta)/[(2+g^2)(1+g^2-2g\cos\theta)^{1.5}]$, with asymmetry factor $g=0.80$. Ozone only absorbs. Two aerosol levels are considered: typical air, with an optical depth of 0.12 at 550~nm above the observer, which is the default for the results; and clean air, with 0.04. At the altitude of the site, the total zenith extinction is 0.25 and 0.17~mag per air mass, respectively.

Radiative transfer uses precomputed transmittance and scattering tables \citep{bruneton2008,bruneton2017}, with the multiple scattering of \citet{hillaire2020} integrated over 576 directions per point. The terminator is computed with the exact fraction of the solar disc above the horizon, and the Moon illuminates the sky with its phase on that date. The same transmittance table gives $T_{\rm v}$ in equation~(\ref{eq:illum}), so that a satellite near the horizon is fainter and redder. The calculation is made at three wavelengths (680, 550 and 440~nm). The $V$ magnitude of a satellite and the brightness of the sky background come from the sum of the three bands with the luminance weights 0.2126, 0.7152 and 0.0722, referred to the solar irradiance at 550~nm, with $V=-26.74$ for the Sun; for a grey surface this normalisation differs by 0.05~mag from the weighted sum of the solar spectrum itself, a difference that is the same for the satellites and for the background.

Besides scattered sunlight, the sky background receives the following contributions:
\begin{itemize}
\item airglow, in the 557.7~nm line (layer at 95~km) and the 630~nm line (at 250~km), with 180~\sten{} at the zenith (one \sten{} unit is one star of magnitude 10 per square degree) and attenuated by the air below the layers;
\item zodiacal light \citep{levasseur1980} and diffuse starlight \citep{benn1998};
\item the Milky Way, from an analytical model in Galactic coordinates, with a surface brightness of 22.3~\masq{} at the edges of the band to 20.5 in the bulge;
\item the 9,096 stars of the Yale Bright Star Catalogue \citep{hoffleit1991}, coloured by their $B-V$ index;
\item light pollution, computed from NASA's Black Marble night-time map within a radius of 400~km, which gives 23.3~\masq{} at the zenith of the site. Each lit point of the map contributes to the zenith with its brightness divided by the distance to the power 2.5, and the scale is fixed by a single reference point, the sky of 17.5~\masq{} adopted for the centre of S\~ao Paulo; the artificial brightness grows from the zenith to the horizon by an empirical law. It is a simplified model, with no validation of its own.
\end{itemize}

The last source is the light of the satellites themselves scattered by the atmosphere. The irradiance of all satellites, before extinction, is summed on a sky map of $32 \times 32$ cells, about 5.6\dg{} on a side, and each cell is treated as a source at its centre. For each direction of the sky, the light of each cell scattered towards the observer is summed, in a plane-parallel atmosphere with the same vertical profiles of air, aerosol and ozone as the sky model. There are three terms: single scattering by air and by aerosol, with their phase functions, and multiple scattering, which includes the light reflected by the ground (albedo 0.30, Table~\ref{tab:assumptions}) and comes from the same table of \citet{hillaire2020} used for the light of the Sun and the Moon. All three are tabulated as functions of the zenith angle of the direction and of that of the source. The scattering angle has a minimum of 3\dg, because the nearest halo of each satellite belongs to the image of the point itself. The module is tested in Section~\ref{sec:val-scatter}, and its effect on the sky background and on the stars is given in Section~\ref{sec:background}.

\subsection{Observer model and visibility criterion}\label{sec:observer}

The rendered image represents what a standing person sees with the naked eye, with the eye 1.80~m above the terrain. The terrain is that of the site, from the Shuttle Radar Topography Mission at 30~m resolution; a satellite hidden by the terrain is neither drawn nor counted. Exposure is limited to that of a dark-adapted eye, and stars and satellites are drawn as points of fixed angular size.

To decide whether a satellite is visible, the naked-eye limiting magnitude is computed in its direction from the sky background $S$, in \masq, with the relation derived from equation~2 of \citet{schaefer1990}, in its scotopic (night-vision) branch, with the background brightness converted from nanolamberts to \masq:
\begin{equation}\label{eq:mlim}
m_{\rm lim} = 7.93 - 5 \log_{10}\!\left(10^{\,4.316 - S/5} + 1\right) .
\end{equation}
The value of $S$ comes from an all-sky map of the background brightness, computed without the stars and without the satellites as points, but with the satellite light scattered by the atmosphere (Section~\ref{sec:atmosphere}). A satellite counts as visible when the magnitude corresponding to the illuminance of equation~(\ref{eq:illum}) is smaller than $m_{\rm lim}$. In a sky of 21.3~\masq, such as the zenith of the site at midnight, equation~(\ref{eq:mlim}) gives $m_{\rm lim}\approx 6.3$. This relation describes the threshold for a stationary point source; applying it to moving sources, in a sky with thousands of bright sources, is an approximation, discussed in Section~\ref{sec:limitations}. \citet{crumey2014} presents a more complete model of the limiting magnitude, with which the count was repeated (Section~\ref{sec:sensitivity}, \emph{Observer and sky}). The count is made by the same program that draws the satellites, with the same shadow, extinction, earthshine and terrain.

\subsection{Simulated scenarios and implementation}\label{sec:scenarios}

The observer is at Alto Para\'{\i}so de Goi\'as, in the Chapada dos Veadeiros, Brazil (14.13\dg~S, 47.51\dg~W; altitude 1,172~m), under one of the darkest skies in the country. The reference scenes use the new-moon night of August or September of each year and the instant when the Sun is 14\dg{} below the horizon, about 56 minutes after sunset. At that instant the sky is already dark and most satellites above the horizon still receive sunlight. The number of satellites in orbit is that of the milestone of each year: 0 in 2026, 100,000 in 2035, 500,000 in 2038 and 1,000,000 in 2040. For 2040, solar midnight and dawn (Sun 14\dg{} below the horizon before rising) were also simulated.

The variation through the night was obtained by repeating the count every 3 minutes, from 1 hour before sunset to 1 hour after sunrise, on the night of 7 to 8 August 2040 (289 instants). All results use typical air unless stated otherwise.

To assess the dependence on latitude and season, the count was repeated at four latitudes (0\dg, 14\dg~S, 30\dg~S and 50\dg~S), at the longitude of the site, on three new-moon nights near the June solstice, the September equinox and the December solstice (10 June and 6 October 2040, and 3 January 2041; each night is labelled by the date of its dawn, and the corresponding dusk falls on the previous day), every 5 minutes over 24 hours, with the full constellation. In this grid the observer is at an ideal dark site: no light pollution, a flat horizon, and the same altitude and air as the reference site, so that only the geometry changes. The grid was then extended to thirteen latitudes, from 80\dg~S to 80\dg~N, and the count was repeated at four longitudes and with six random draws of the constellation.

For comparison with the literature, the satellites brighter than magnitudes 3, 4, 5 and 6, after extinction, were also counted. Visible stars were counted in the Yale Bright Star Catalogue with the same criterion as the satellites (equation~\ref{eq:mlim}, with the sky background of each direction), above the mathematical horizon, with an extinction of 0.25~mag per air mass and the air mass of \citet{kasten1989}.

The simulation runs on the graphics processor, in WebGL2, and recomputes the position and brightness of up to 1,000,000 satellites every frame. It is deterministic: the same date produces the same image and the same count. The code was written with generative-AI assistance (see the Acknowledgements).

\section{Validation}\label{sec:validation}

The validation has three parts: the sky background, which sets the limiting magnitude, is compared with published measurements; the reflectance model is applied to observations of Starlink satellites; and the calculation of the satellite light scattered by the atmosphere is tested.

\subsection{Sky background}\label{sec:val-sky}

\begin{figure}
\centering
\includegraphics[width=\columnwidth]{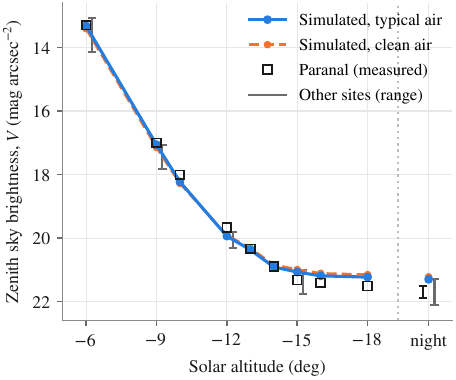}
\caption{Zenith sky brightness in the $V$ band as a function of solar altitude, with no Moon and no satellites. Lines: simulation at the Chapada dos Veadeiros, with typical and with clean air. Squares: measurements at Paranal \protect\citep{patat2006}; the black bar at ``night'' is the Paranal dark-time range \protect\citep{patat2003,patat2008}. Grey bars: range of the other measurements \protect\citep{koomen1952,krisciunas1997,krisciunas2007}.}
\label{fig:zenith}
\end{figure}

Figure~\ref{fig:zenith} shows the zenith sky brightness simulated at the site, with no Moon and no satellites, alongside measurements, from civil twilight to midnight. Each simulated value is the mean of $3\times3$ pixels of the all-sky map of the background brightness, a region of 1.4\dg.

The main reference is the set of measurements at Paranal, at 2,635~m. Down to $-15\dg$ the polynomial of table~1 of \citet{patat2006} is used, which has a scatter of 0.18~mag; at $-16\dg$ and $-18\dg$, the median of the points in their fig.~5; and for the night after the end of astronomical twilight, the values of \citet{patat2003,patat2008}. The other measurements are those of \citet{koomen1952}, in Maryland and at Sacramento Peak, converted from luminance, and the annual means of Mauna Kea and Cerro Tololo \citep{krisciunas1997,krisciunas2007}.

The simulation follows the Paranal measurements over 8 magnitudes, from 13.3~\masq{} with the Sun at $-6\dg$ to 21.5 with the Sun at $-18\dg$, where the simulation gives 21.2. The largest difference in that interval is 0.28~mag with typical air and 0.36 with clean air, with no scale factor fitted to the measurements (the two corrections made to the model in the light of these data are described below). At midnight the simulation is 0.2 to 0.6~mag brighter than Paranal. That difference is expected: in August the zenith of the site has the Milky Way and the ecliptic high in the sky, and the simulation includes local light pollution, whereas the dark-time measurements are of fields away from the Milky Way.

The comparison also served to correct the model. In an earlier version the simulated sky was about 1~mag too dark between $-10\dg$ and $-12\dg$, because of the small number of directions (64) in the multiple-scattering integral, and 0.3 to 0.6~mag too dark at night-time, for lack of zodiacal light and diffuse starlight. Both corrections were physical, with no scale factor. The first is a matter of numerical convergence: with the present 576 directions, the twilight zenith differs by at most 0.02~mag from the value computed with 2,304. Even so, because the model was corrected in the light of these same data, the agreement of Fig.~\ref{fig:zenith} is not a blind test.

Most visible satellites are away from the zenith: at the peak of the count (Section~\ref{sec:night}), 93 per cent are below 60\dg{} elevation and 53 per cent between 10\dg{} and 30\dg. Away from the zenith, the background was compared with the measurements of \citet{koomen1952}, who tabulate the twilight sky brightness at six elevations and six azimuths relative to the Sun, at Sacramento Peak (2,800~m) and in Maryland (30~m). The comparison was made relative to the zenith of each table, through the magnitude difference between each direction and the zenith, so as not to depend on the absolute calibration of the measurements or on the definition of the solar altitude. The six directions where the satellites concentrate were used: elevations of 10\dg{} and 30\dg, at 90\dg, 135\dg{} and 180\dg{} from the azimuth of the Sun.

With the Sun between $-6\dg$ and $-15\dg$, the mean difference between the simulation and the Maryland measurements is between $-0.2$ and $+0.4$~mag with typical air and between $-0.2$ and $+0.2$ with clean air; relative to Sacramento Peak, it is between $+0.6$ and $+0.8$ with typical air and between $+0.4$ and $+0.6$ with clean air. A positive value means that in the simulation the low-elevation sky is darker relative to the zenith than in the measurement. The two series of measurements differ from each other by 0.3 to 0.8~mag, and the site, at 1,172~m, is at an intermediate altitude. The simulation therefore reproduces the distribution of brightness over the sky measured at sea level and is up to 0.8~mag darker, at low elevation, than that measured on a mountain. Removing the Milky Way from the calculation changes these differences by at most 0.1~mag. The effect of this difference on the counts is given in Section~\ref{sec:sensitivity} (\emph{Observer and sky}). Two limitations remain. The off-zenith measurements are from two northern sites and extend only to a solar altitude of $-15\dg$. And Fig.~\ref{fig:zenith} compares a site at 1,172~m with an observatory at 2,635~m. To measure the effect of that difference, the zenith was recomputed at the altitude and latitude of Paranal, with no light pollution. In twilight, with the same air, the values change by less than 0.1~mag relative to those of the site, and the largest difference from the measurements is 0.29~mag with clean air and 0.28 with typical air. At midnight the simulation gives 21.4~\masq{} with clean air, 0.1~mag brighter than the measured range (21.5 to 21.9), and 21.6 without the Milky Way, within it. The agreement at the zenith therefore does not depend on the difference in altitude.

\subsection{Reflectance model of the satellites}\label{sec:val-sat}

No AI1 is in orbit. The reflectance model was therefore tested on Starlink v1.5 satellites, whose geometry, BRDFs and photometry were published by \citet{fankhauser2023}. The data accompanying that paper contain 1,173 observations from the Pomenis Observatory, on Mount Lemmon (Arizona), each giving the position and magnitude of the satellite. The ranges are 472 to 1,317~km, the phase angles 11\dg{} to 145\dg{} and the magnitudes 0.7 to 13.1.

The reflectance model of Section~\ref{sec:photometry} was applied to each observation by a separate calculation that copies the formulae of the simulation, with the geometry described by those authors: a 3.64~\msq{} chassis facing the nadir and a 22.68~\msq{} solar array, vertical and facing the Sun. The array received the parameters of the AI1 array (albedo 0.05; glass with $F_0=0.02$ and a 1.4\dg{} spread). The chassis was treated as a diffuse plate with the albedo of the AI1 bus (0.3). No parameter was fitted to the observations. The implementation was first checked against three results of those authors for the same data: the fitted diffuse sphere (area--albedo product of 0.65~\msq; published value 0.65) and the model with laboratory BRDFs (correlation of 0.69; published value 0.69), both published in the paper, and the fitted Phong model (rms error of 0.75~mag, compared with 0.76 in the accompanying analysis notebooks; correlation of 0.69, compared with the published 0.68). Table~\ref{tab:starlink} compares the models.

\begin{table}
\centering
\caption{Computed and observed magnitudes of Starlink v1.5 satellites, in 1,173 observations. The error is the computed minus the observed magnitude; a negative value means a model brighter than the satellite. The mean errors of the unfitted models use the $V$ magnitude of the Sun ($-26.74$); the magnitudes of the observation file are in the AB system, with no filter stated, and with the zero point adopted by \protect\citet{fankhauser2023}, 0.32~mag brighter, they would be $+0.52$ and $-0.97$.}
\label{tab:starlink}
\begin{tabular}{p{3.3cm}cccc}
\hline
\RaggedR Model & Fitted & Mean & Std. & Corr. \\
 & param. & (mag) & (mag) & \\
\hline
\RaggedR Diffuse sphere & 1 & $0.00$ & 1.17 & 0.47 \\
\RaggedR Laboratory-measured BRDFs$^{a}$ & 0 & $+0.84$ & 0.81 & 0.69 \\
\RaggedR Fitted Phong model$^{a}$ & 6 & $-0.01$ & 0.75 & 0.69 \\
\RaggedR This work, AI1 parameters & 0 & $-0.65$ & 0.92 & 0.60 \\
\RaggedR This work, array and chassis albedos fitted & 2 & $+0.03$ & 0.90 & 0.58 \\
\hline
\multicolumn{5}{l}{$^{a}$ Models of \citet{fankhauser2023}.}
\end{tabular}
\end{table}

With no fitting, the model of this work predicts the magnitudes with a mean error of $-0.65$~mag, that is, satellites brighter than observed, and a standard deviation of 0.92~mag. The scatter is smaller than that of the fitted diffuse sphere (1.17) and larger than that of the model with laboratory BRDFs (0.81). The error depends on phase angle: the model is about 1~mag too bright below 90\dg{} and 0.5~mag too faint above 120\dg, where it lacks the forward scattering of surfaces that it does not describe.

The sign of the mean error is explained by the materials. The observed satellites have deliberately darkened surfaces, with a reflective film on the chassis and a pigmented array rear side. Away from the specular reflection, the laboratory BRDFs are equivalent to a diffuse albedo of 0.009 for the array and 0.03 to 0.06 for the chassis, compared with the 0.05 and 0.3 adopted for the AI1. With these two albedos fitted to the observations, the reflectance model gives a mean error close to zero for 0.014 on the array and 0.18 on the chassis (last row of Table~\ref{tab:starlink}).

The test is a consistency test of the reflectance model, not a validation of the brightness of the AI1. It checks the reflection formulae, the geometry and the magnitude scale on a real satellite, with an error of the order of 1~mag; the code of the simulation is not exercised by it. It does not measure the surfaces of the AI1: the bus and the radiator have no equivalent on Starlink (the chassis was treated as a plate, and equation~\ref{eq:bus}, for the sphere, does not enter the test), and 85 per cent of the brightness predicted for Starlink comes from the chassis lit at grazing incidence rather than from the array, which shows its cell side in only 333 of the 1,173 observations. The effect on the counts of surfaces as dark as those of Starlink v1.5 is given in Section~\ref{sec:sensitivity} (\emph{Surfaces}).

\subsection{Satellite light scattered by the atmosphere}\label{sec:val-scatter}

The module that computes the satellite light scattered by the atmosphere (Section~\ref{sec:atmosphere}) is simpler than the sky model: it uses a plane-parallel atmosphere, sources grouped in cells of 5.6\dg{} and tabulated multiple scattering. It was tested in three ways.

In the first, the full Moon took the place of the satellites, as a single source, on a night of August 2040 at the site, with the Moon at 60\dg, 45\dg, 30\dg{} and 20\dg{} elevation and the Sun more than 20\dg{} below the horizon. The sky brightness it produces was computed in three ways, in 61 directions between 20\dg{} and 90\dg{} elevation: with the full atmosphere model; with the satellite module; and with the empirical formula of \citet{krisciunas1991}, fitted to measurements of the moonlit sky at Mauna Kea, with the extinction of 0.25~mag per air mass of the site. At 25\dg{} or more from the Moon, the ratio of the full model to the empirical formula has a median of 1.01 and ranges from 0.83 to 1.36, which is a second test of the sky model, independent of the twilight measurements of Section~\ref{sec:val-sky}. The ratio of the satellite module to the full model has a median of 1.00 and ranges from 0.84 to 1.10 over the 61 directions; at 60\dg{} or more from the Moon it ranges from 0.95 to 1.04. Repeated with the Moon at 20\dg, 15\dg{} and 12\dg{} elevation and with directions down to 10\dg, the test gives ratios of 0.80 to 1.14 over 64 directions (median 1.00), and of 0.90 to 1.06 in the directions at 10\dg{} and 15\dg. The deviation comes from the position of the source and not from the viewing direction: the Moon at 15\dg{} and at 12\dg{} falls in the same cell of the map, centred at 12.8\dg, and the module is 10 per cent below the full model in the first case and 5 per cent above it in the second (medians), because near the horizon the extinction changes quickly with elevation. Since the satellites are distributed within each cell, this error largely cancels. The two calculations use the same multiple-scattering table, so the test checks what is specific to the module: the plane-parallel atmosphere, the single scattering and the grouping in cells. The test also served to correct the module. In an earlier version, which had single scattering only, the median ratio was 0.78 at less than 35\dg{} from the Moon, 0.55 between 35\dg{} and 60\dg, and 0.41 at 60\dg{} or more: multiple scattering and the light reflected by the ground account for more than half of the brightness far from the source. The correction was physical, with no scale factor; even so, the agreement with the full model is not a blind test.

In the second, the formula of \citet{krisciunas1991} was applied to the same map of direct satellite light that feeds the module, which reproduces the method of \citet{hainaut2026}. In the 2040 dusk scene the module gives 178~\sten{} at the zenith, compared with 147 from the formula (a ratio of 1.21); at 30\dg{} elevation the ratio goes from 1.12, at the azimuth of the Sun, to 1.76, at the opposite azimuth, where the satellites concentrate. With the Sun at $-21\dg$ the ratio is 1.43 at the zenith and ranges from 1.15 to 1.70 in the other directions. The module is therefore 12 to 76 per cent above the formula. Without multiple scattering and the light reflected by the ground it was below it (a ratio of 0.82 at the zenith, in the earlier version): the formula falls between the two calculations. The Moon test shows a difference of the same sign near the source: at less than 35\dg{} from the Moon, the full model and the module are above the formula (median ratios of 1.36 and 1.23), which, according to its authors, underestimates aerosol scattering near the source. With the satellites spread over a large part of the sky, every direction has sources nearby.

In the third, the satellite of the model was replaced by that of \citet{hainaut2026}, with magnitude 5 at 550~km and no dependence on phase angle, with the Sun at $-21\dg$, the condition of that work. The scattered light at the zenith amounts to 1.1 per cent of a sky of 22~\masq, compared with 0.68 per cent there; with the formula of \citet{krisciunas1991} applied to the map of this model it would be 0.9 per cent. At 30\dg{} elevation, at the azimuth of the Sun, it amounts to 3.1 per cent, compared with 0.94 per cent; in that direction the constellation of this work also puts more direct light (21 per cent of the same sky, compared with 9.5 per cent). The ratio of scattered to direct light is 0.22 at the zenith and 0.15 at 30\dg, compared with 0.18 and 0.10 in that work. Between 2.7 thousand satellites, with extinction, and 5.0 thousand, without it, are brighter than magnitude 7, compared with about 2,000 there, with another constellation. By the visibility criterion of this work, only 0.5 thousand of these satellites would be seen with the naked eye.

The first test indicates that the module reproduces the full sky model to within 16 per cent for a single source at 20\dg{} elevation or more, and to within about 20 per cent for a source between 12\dg{} and 20\dg, in directions down to 10\dg; sources below 12\dg{} were not tested. The second and the third indicate that it is above the empirical formula when the sources fill a large part of the sky. The effect of a smaller or larger scattered light on the counts and on the stars is measured in Section~\ref{sec:sensitivity}.

\section{Results}\label{sec:results}

Unless stated otherwise, the numbers are for the reference scenario, with typical air.

\subsection{Growth of the constellation}\label{sec:growth}

Table~\ref{tab:scenes} gives the counts of each scene in the reference scenario. About 1.8 thousand satellites are visible to the naked eye with 100,000 in orbit, 7.0 thousand with 500,000 and 20.8 thousand with 1,000,000, that is, 1.4 to 2.1 per cent of the satellites in orbit. The fraction changes from one milestone to the next because the mix of shells changes (Section~\ref{sec:shells}) and, to a lesser degree, because the scenes are on different nights: 1 September 2035, 29 August 2038 and 7 August 2040, the new-moon nights of each year. With the three populations counted on 7 August of their own year, with the Moon switched off, the counts of 2035 and 2038 become 1.96 and 7.26 thousand (11 and 4 per cent higher), and the fractions 2.0, 1.5 and 2.1 per cent: the date accounts for part of the 2035 difference, and the mix of shells, with the position of the planes of shell~4 in 2038 (Section~\ref{sec:shells}), for the rest.

\begin{table*}
\centering
\caption{Satellites above the horizon, sunlit and visible to the naked eye at the instant of each scene, over the whole sky of the Chapada dos Veadeiros, in the reference scenario. Local times are UTC$-$3. ``Sunlit'' satellites are those above the horizon that receive at least 1 per cent of the sunlight.}
\label{tab:scenes}
\begin{tabular}{llrrrrrc}
\hline
Scene & Date and local time & In orbit & Above & Sunlit & Visible, & Visible, & Brightest \\
 & & & horizon & & typical air & clean air & (mag) \\
\hline
2035, dusk & 1 Sep 2035, 19:00 & 100,000 & 9,078 & 8,204 & 1,773 & 1,911 & 0.1 \\
2038, dusk & 29 Aug 2038, 18:59 & 500,000 & 29,234 & 25,036 & 6,970 & 7,390 & 0.0 \\
2040, dusk & 7 Aug 2040, 18:59 & 1,000,000 & 93,075 & 82,589 & 20,751 & 22,235 & 0.1 \\
2040, midnight & 8 Aug 2040, 00:16 & 1,000,000 & 51,261 & 0 & 0 & 0 & -- \\
2040, dawn & 8 Aug 2040, 05:32 & 1,000,000 & 93,615 & 83,826 & 22,543 & 24,194 & 0.1 \\
\hline
\end{tabular}
\end{table*}

In the 2040 dusk scene, 93 thousand satellites are above the horizon, 83 thousand of them sunlit, and a quarter of the sunlit ones (20.8 thousand) are visible to the naked eye. The brightest satellite has magnitude 0.1, comparable to Vega. With clean air the counts are 6 to 8 per cent higher. The instant of the scenes, with the Sun at $-14\dg$, is within 3 minutes of the nightly maximum of the count (Section~\ref{sec:night}).

Table~\ref{tab:scenarios} shows the same scenes in the three plane scenarios. The 2040 dusk count ranges from 15.9 thousand, with exact nodes, to 25.2 thousand, with all planes at 18:00; the 2035 count, from 1.0 to 2.2 thousand. At dawn the difference between the two two-plane scenarios almost disappears.

\begin{table}
\centering
\caption{Satellites visible to the naked eye in the reference scenes, in the three scenarios for the planes of shells 2, 4 and 6 (Section~\ref{sec:constellation}). Chapada dos Veadeiros, typical air, shell~4 with the 97.2\dg{} given in the order.}
\label{tab:scenarios}
\begin{tabular}{p{2.5cm}rrrr}
\hline
\RaggedR Plane scenario & 2035 & 2038 & 2040 & 2040 \\
 & dusk & dusk & dusk & dawn \\
\hline
\RaggedR Two planes, nodes $\pm10\dg$ (reference) & 1,773 & 6,970 & 20,751 & 22,543 \\
\RaggedR Two planes, exact nodes & 977 & 5,711 & 15,920 & 22,345 \\
\RaggedR All planes at 18:00 $\pm$ 45~min & 2,175 & 7,829 & 25,237 & 27,095 \\
\hline
\end{tabular}
\end{table}

\begin{figure*}
\centering
\includegraphics[width=0.495\textwidth]{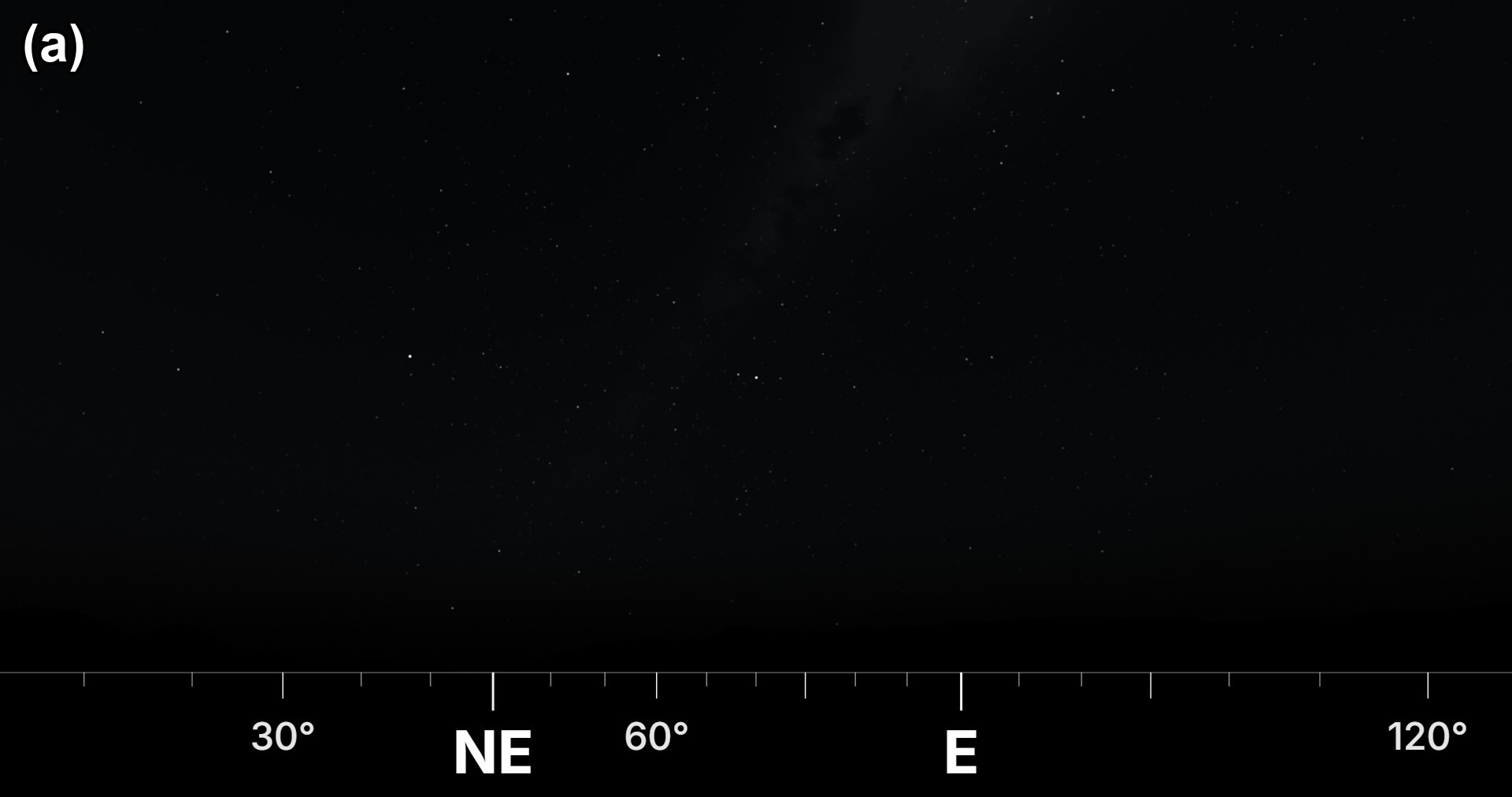}\hfill
\includegraphics[width=0.495\textwidth]{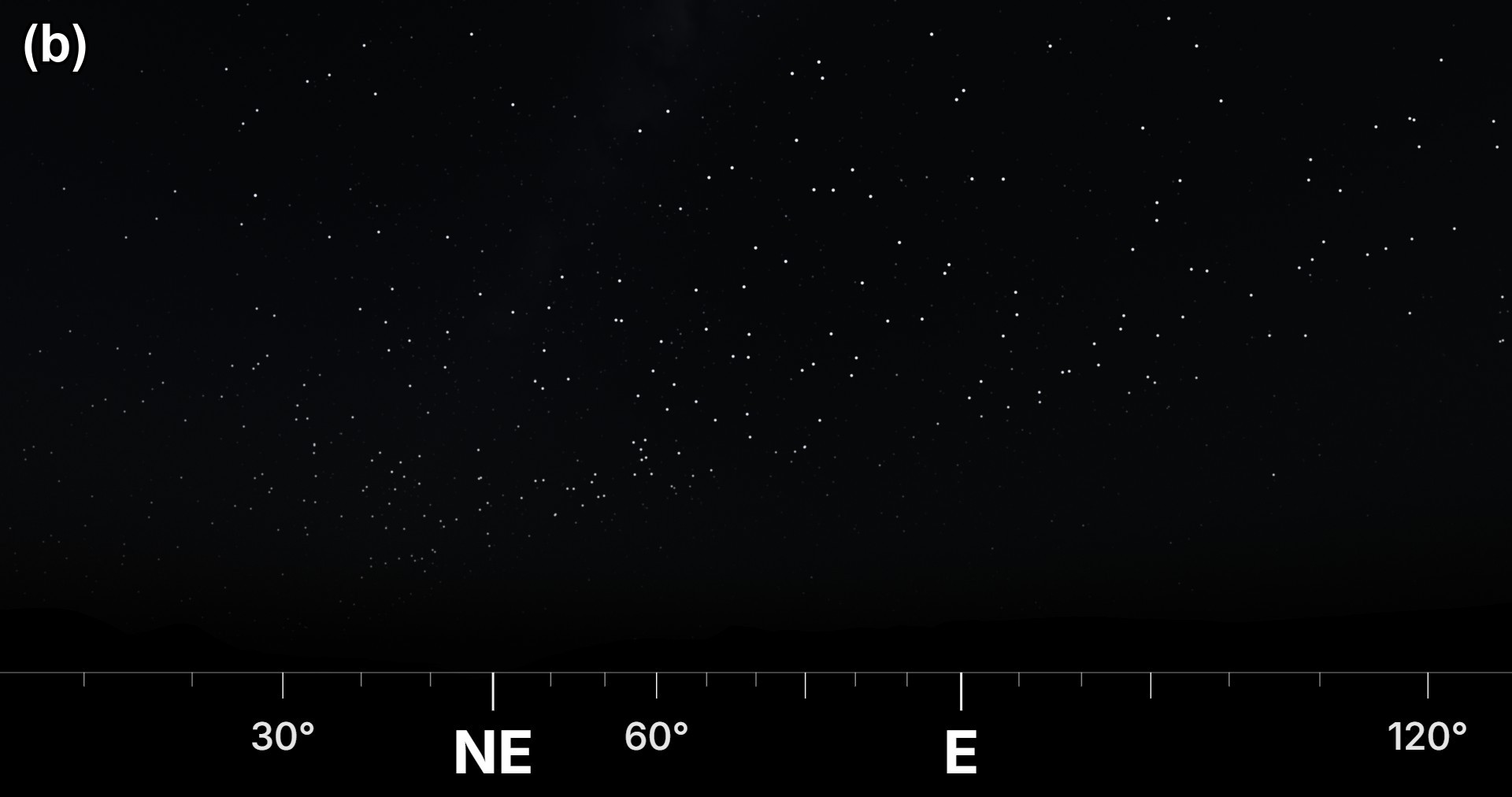}\\[2pt]
\includegraphics[width=0.495\textwidth]{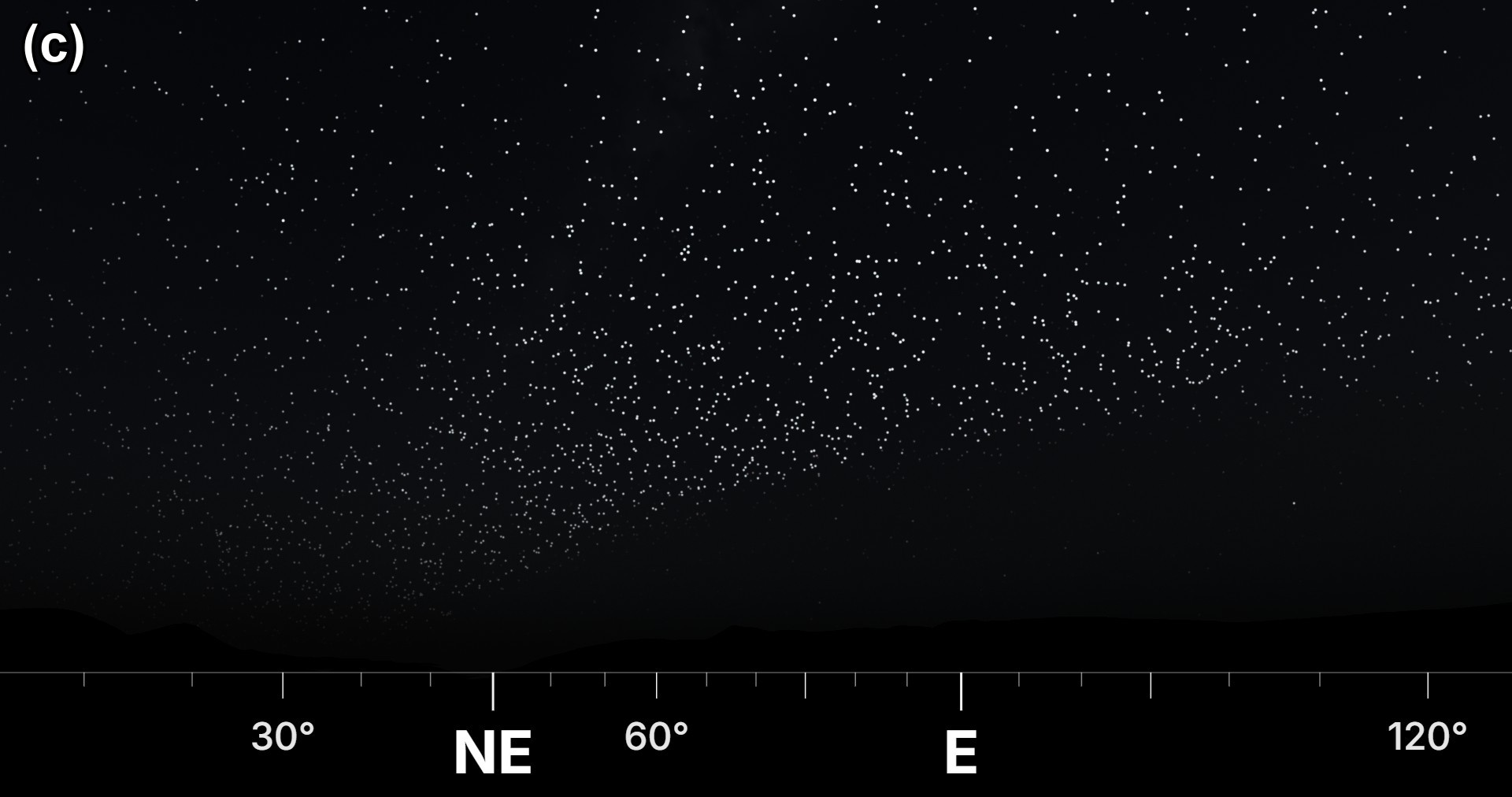}\hfill
\includegraphics[width=0.495\textwidth]{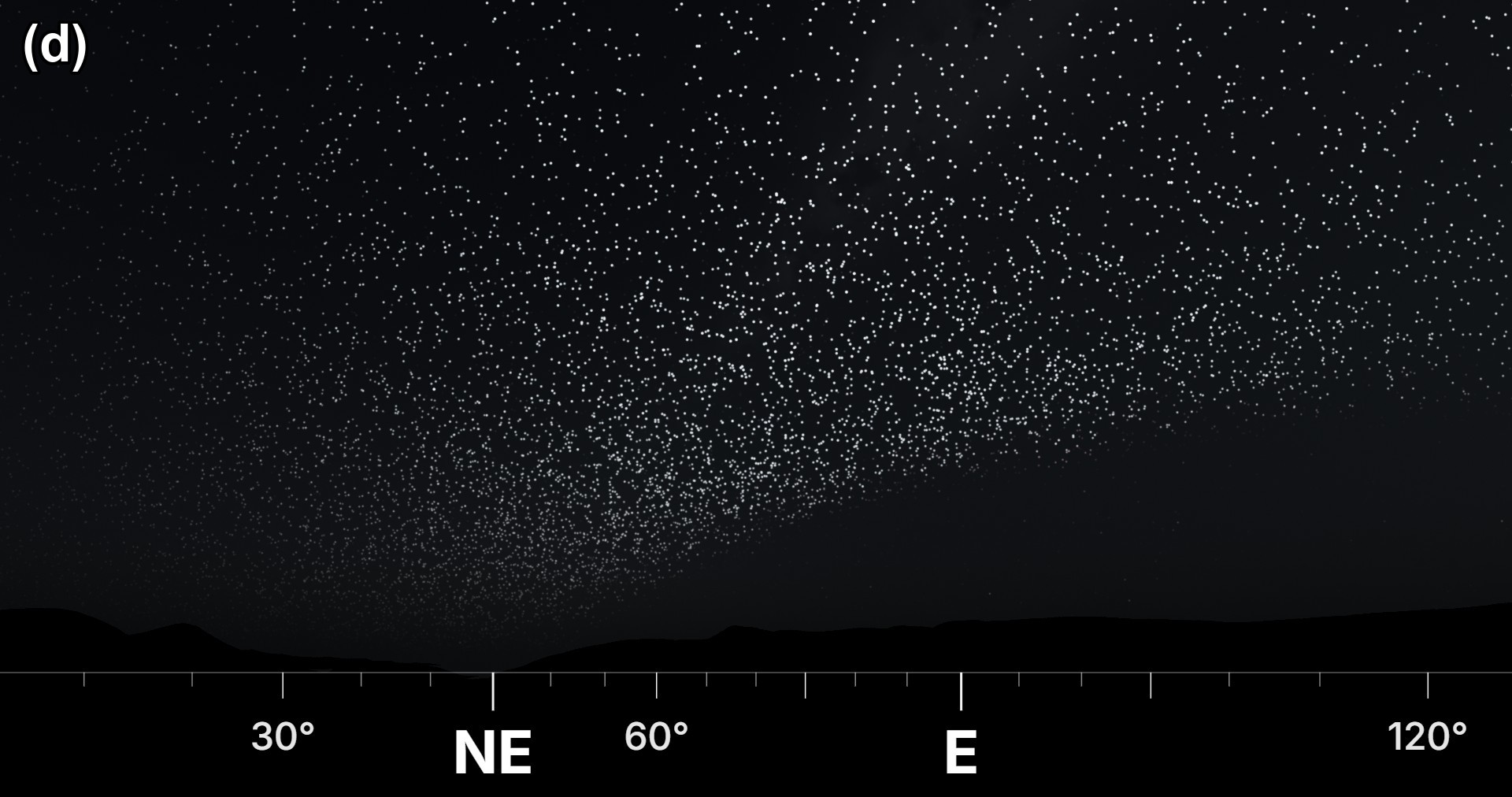}
\caption{Naked-eye sky at the Chapada dos Veadeiros at the four milestones of the constellation, with the Sun 14\dg{} below the horizon, in the reference scenario. (a) 12 August 2026, no Starmind satellite in orbit; (b) 1 September 2035, 100,000 in orbit, 1,773 visible; (c) 29 August 2038, 500,000 in orbit, 6,970 visible; (d) 7 August 2040, 1,000,000 in orbit, 20,751 visible. New-moon nights, typical air; azimuth 70\dg, elevation 26\dg, field of view 80\dg. The scale at the bottom marks the azimuth along the horizon. The numbers of visible satellites refer to the whole sky, not only to the field of the image. The points have a fixed size and do not represent brightness to scale.}
\label{fig:sky}
\end{figure*}

Figure~\ref{fig:sky} shows the same field of the sky, with the same position of the Sun, in the four years. In 2026 only the stars and the Milky Way are seen. In 2035 the satellites already outnumber the stars in this field, and in 2040 they fill it.

\subsection{Distribution over the sky}\label{sec:distribution}

\begin{figure}
\centering
\includegraphics[width=\columnwidth,trim=420 0 420 0,clip]{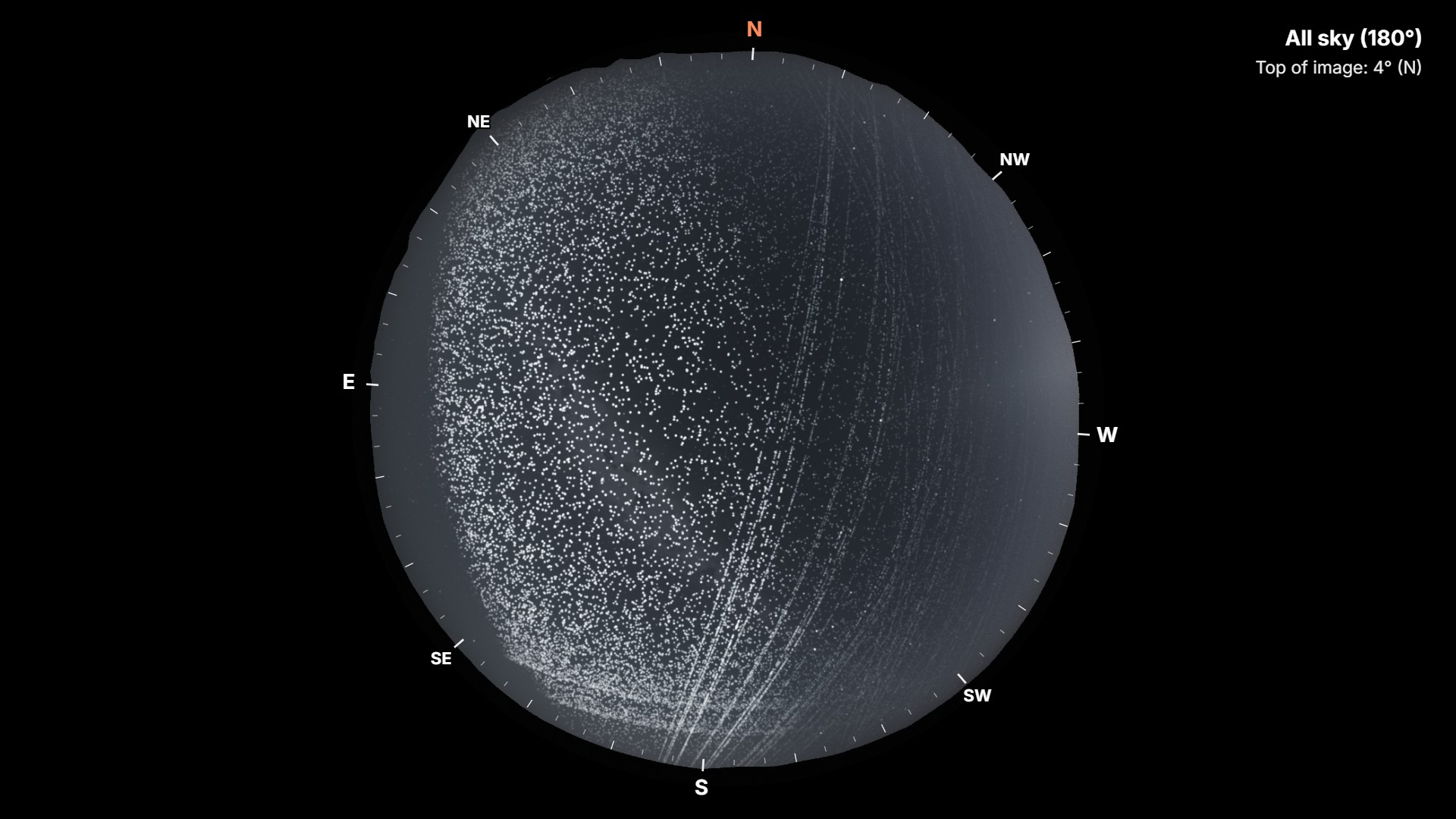}
\caption{The whole sky on 7 August 2040 at 18:59, with 1,000,000 satellites in orbit, in the reference scenario; 20.8 thousand satellites are visible to the naked eye. Projection of 180\dg, with the zenith at the centre, the horizon at the edge of the circle and north at the top; east is on the left, as on a sky map.}
\label{fig:allsky}
\end{figure}

Figure~\ref{fig:allsky} shows the whole sky at the instant of the 2040 dusk scene. The visible satellites are not evenly distributed: they concentrate in the eastern half of the sky, opposite to the Sun, which set in the west-northwest. Two effects of the model contribute to this asymmetry. By equation~(\ref{eq:panel}), the array is seen from the front only by an observer looking away from the Sun; on the Sun's side the observer sees the rear of the array, which receives only earthshine. In addition, the sky background is brighter in the west, where twilight remains, which lowers the limiting magnitude in that direction. The count does not separate the two effects.

In elevation, 93 per cent of the visible satellites are below 60\dg, and 53 per cent between 10\dg{} and 30\dg. Near the horizon, from east to southeast, there is a strip with no satellites. It is the Earth's shadow, which rises from the antisolar point and first covers the lowest satellites in that direction. The satellites of shells 2 and 6 appear aligned in arcs from north to south, one per orbital plane; those of shell~4, whose nodes are spread, form no arcs.

\subsection{Variation through the night}\label{sec:night}

\begin{figure}
\centering
\includegraphics[width=\columnwidth]{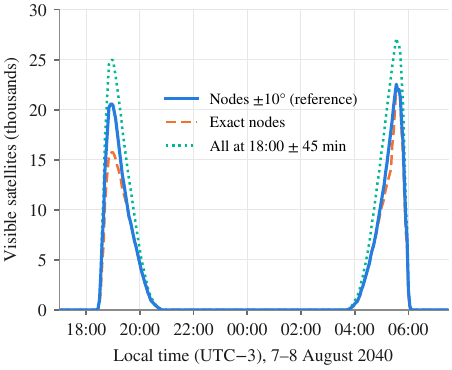}
\caption{Satellites visible to the naked eye at the same time through the night of 7 to 8 August 2040, at the Chapada dos Veadeiros, in the three plane scenarios, with 1,000,000 satellites in orbit and typical air. Counts every 3 minutes, from 1 hour before sunset to 1 hour after sunrise.}
\label{fig:night}
\end{figure}

Figure~\ref{fig:night} shows the number of visible satellites through the night of 7 to 8 August 2040, in the three plane scenarios. The curves have two peaks, one at dusk and one at dawn, separated by almost seven hours with no visible satellite.

In the reference scenario the first satellites become visible at 18:27, about 25 minutes after sunset (18:03). The count rises as the sky darkens, and the largest sampled value is 20.6 thousand, at 18:57 (the 3-minute sampling misses the maximum: with a 1-minute step it is 20.9 thousand, at 18:58, and at 18:59, the instant of the scene, the count is 20.8 thousand), with the Sun 13.5\dg{} below the horizon, before the end of astronomical twilight (19:16). From then on the Earth's shadow rises in the sky and extinguishes the satellites. The last ones are seen at 20:48, 2~h~45~min after sunset. In the other two scenarios the times are the same within 3 minutes, and the maxima are 15.7 and 25.0 thousand.

From 20:48 to 03:45 no satellite is visible. During part of that interval there are still sunlit satellites above the horizon, but low, on the Sun's side, and fainter than the limiting magnitude. At solar midnight (00:16) the Sun is 88\dg{} below the horizon, and the Earth's shadow covers all shells, up to 1,002~km, over the whole sky: 51 thousand satellites are above the horizon, all in shadow. Before dawn the cycle reverses. Satellites become visible again at 03:45, the largest sampled value is 22.6 thousand, at 05:33, and the last are seen at 06:06, about 25 minutes before sunrise (06:29).

At each end of the night satellites are visible for about 2~h~20~min, in all three scenarios. On this night the dawn peak is 9 per cent higher than the dusk peak in the reference scenario, 42 per cent higher with exact nodes and 9 per cent higher with all planes at 18:00; the difference changes through the year (Section~\ref{sec:shells}).

\subsection{Latitude and season}\label{sec:latitude}

\begin{figure}
\centering
\includegraphics[width=\columnwidth]{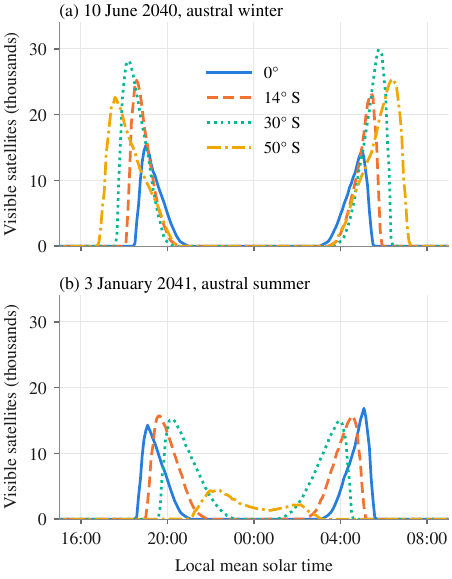}
\caption{Satellites visible to the naked eye at the same time, from 15:00 to 09:00 local mean solar time, at four latitudes, in the reference scenario, for an ideal dark site and 1,000,000 satellites in orbit. Counts every 5 minutes.}
\label{fig:latitudes}
\end{figure}

Figure~\ref{fig:latitudes} shows the count through the night at four latitudes, in austral winter and summer; the twelve nights of this grid are summarised in Table~\ref{tab:grid} (Appendix~\ref{app:tables}). The two-peak pattern repeats at all latitudes.

Three results stand out. First, the highest peaks occur in winter: 29.8 thousand at 30\dg~S and 25.2 thousand at 14\dg~S in June, compared with 15.2 and 15.7 thousand in January. \citet{boley2026} also find the largest effects in winter. Second, the peak does not grow monotonically with latitude: in winter it is highest at 30\dg~S and lower both at the equator and at 50\dg~S. Third, the interval with no satellites in the middle of the night depends on latitude and season. From 0\dg{} to 30\dg~S, in winter, the continuous interval around midnight lasts 5.9 to 7.3~h (the column ``hours with none'' of Table~\ref{tab:grid} gives 6.7 to 8.2~h, because it also counts the bright twilight, in which no satellite is seen yet). At 50\dg~S the interval disappears in spring and summer: satellites are visible throughout the dark part of the night; the 1.2 and 1.4~h with none in Table~\ref{tab:grid} are the bright twilight just after sunset and before sunrise.

\begin{figure}
\centering
\includegraphics[width=\columnwidth]{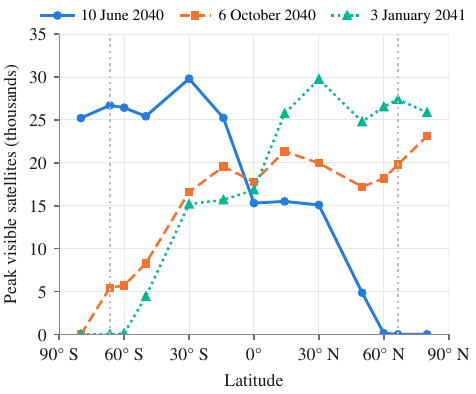}
\caption{Largest number of satellites visible to the naked eye at the same time in 24 hours, by latitude, at three times of the year, in the reference scenario, for an ideal dark site and 1,000,000 satellites in orbit (values of Table~\ref{tab:latmax}). The vertical dotted lines mark the polar circles.}
\label{fig:latmax}
\end{figure}

The grid was then extended to thirteen latitudes, from 80\dg~S to 80\dg~N, on the same three nights (Fig.~\ref{fig:latmax} and Table~\ref{tab:latmax}). In the winter of each hemisphere the maximum is between 24.8 and 29.8 thousand from 14\dg{} to 80\dg{} of latitude, with the highest value at 30\dg{} (29.8 thousand in the south and 29.7 thousand in the north). In summer, above 60\dg{} the sky does not get dark enough: the count is zero poleward of the polar circle and barely exceeds a hundred at 60\dg. At 80\dg, in the polar night, the Sun spends the whole day between 13\dg{} and 33\dg{} below the horizon, and satellites are visible for all 24 hours, with more than 10,000 visible for over 12 hours. \citet{boley2026} also report visibility throughout the day in the polar regions.

In the reference scenario the two hemispheres are almost symmetric, because half of the planes have the ascending node at 06:00 and half at 18:00. With all planes at 18:00 the northern winter gives higher counts than the southern at high latitudes: 32.2 thousand at 80\dg~N in January, compared with 19.1 thousand at 80\dg~S in June. With all planes at 06:00 (a variant used only here) the asymmetry reverses (20.8 and 32.9 thousand).

Longitude and the random draw of the constellation matter little. At four longitudes, on the same June night, the peaks at 14\dg~S and at 50\dg~N differ by at most 2 per cent at dusk and 4 per cent at dawn. With six different draws of the satellites, the 2040 dusk count at the site is between 20.4 and 20.8 thousand. The draw of the node offset of each plane matters more, because the planes are few (108 in shells 2, 4 and 6): with six draws the 2040 count is between 19.7 and 21.5 thousand at dusk and between 22.0 and 25.0 thousand at dawn, and the 2035 count between 1.4 and 1.8 thousand. The terrain and light pollution of the site reduce the count by about 2 per cent relative to the ideal dark site.

\subsection{Contribution of each shell}\label{sec:shells}

Table~\ref{tab:byshell} separates the 2040 count by shell, in the three scenarios. Shells 1, 3 and 5, at about 30\dg{} inclination, give about 13.3 thousand visible satellites at both ends of the night and in all three scenarios. Shell~4, whose planes drift, gives about 2.4 thousand in all cases. All the difference between the scenarios comes from shells 2 and 6.

\begin{table}
\centering
\caption{Visible satellites by shell in the 2040 scenes, in the three plane scenarios. Chapada dos Veadeiros, 7 and 8 August 2040, Sun at $-14\dg$.}
\label{tab:byshell}
\begin{tabular}{p{1.9cm}lrrrr}
\hline
\RaggedR Plane scenario & Scene & Shells & Shell & Shell & Shell \\
 & & 1, 3, 5 & 2 & 4 & 6 \\
\hline
\RaggedR Nodes $\pm10\dg$ & dusk & 13,373 & 1,447 & 2,485 & 3,446 \\
\RaggedR (reference) & dawn & 13,220 & 1,050 & 2,337 & 5,936 \\
\RaggedR Exact nodes & dusk & 13,421 & 0 & 2,499 & 0 \\
 & dawn & 13,275 & 599 & 2,416 & 6,055 \\
\RaggedR All at 18:00 & dusk & 13,193 & 2,050 & 2,375 & 7,619 \\
\RaggedR $\pm$ 45~min & dawn & 13,054 & 2,435 & 2,214 & 9,392 \\
\hline
\end{tabular}
\end{table}

With exact nodes, no satellite of shells 2 and 6 is visible at dusk on this night. A satellite in a plane on the terminator is seen by the observer at a phase angle larger than 90\dg: the array shows its rear side (equation~\ref{eq:panel}), and what remains is the bus, which at that range and phase is fainter than the limiting magnitude. The satellites of shells 2 and 6 enter the count only when the plane is displaced towards the night side. This happens in three ways. The first is the node offset of each plane (the scenarios with nodes within $\pm10\dg$ and with all planes at 18:00). The second is the equation of time, which shifts the planes by up to 16 minutes relative to the true Sun over the year (Section~\ref{sec:constellation}). The third is the season, which changes the position of the terminator relative to the planes.

The contribution of shells 2 and 6 therefore varies strongly through the year, whereas that of the 30\dg{} shells hardly changes. At 14\dg~S, at the ideal dark site and in the reference scenario, shells 2 and 6 together give 9.8 thousand visible satellites at the dusk peak in June, 5.2 thousand in August, 3.3 thousand in October and none in January; at the dawn peak, 7.7 thousand, 7.2 thousand, none and none. The 30\dg{} shells give 13.1 to 14.1 thousand on all dates. The seasonal variation at 14\dg~S thus comes almost entirely from shells 2 and 6.

The equation of time was isolated with a test: the planes of shells 2 and 6 were tied to the true Sun of each night instead of the mean Sun. In August, when the true Sun is 5.7 minutes behind, the count of these shells goes from 5.2 to 7.2 thousand at dusk and from 7.2 to 4.8 thousand at dawn, and the order of the two peaks reverses. In October, with the Sun 12 minutes ahead, it goes from 3.3 to 1.0 thousand at dusk. A few minutes in the local time of the planes thus change the count of these shells by tens of per cent.

The contribution of shell~4 depends on the epoch, because its planes drift. In 2038, when the nodes of this shell cover only part of the local times, it has no visible satellite at dusk and 2.2 thousand at dawn of the same night; the total count is then 8.6 thousand at dawn, compared with 7.0 thousand at dusk. The effect of the position of the planes of this shell is measured in Section~\ref{sec:sensitivity} (\emph{Constellation}).

\subsection{Sky background and stars}\label{sec:background}

The light of the satellites scattered by the atmosphere brightens the sky background. Table~\ref{tab:s10} shows the effect in the 2040 dusk scene: with typical air the background becomes 0.30~mag brighter at the zenith and 0.64~mag brighter at 30\dg{} elevation, in the east. The direct light of the satellites too faint for the eye, which is not added to the background, would brighten it by at most 0.05~mag; the effect comes from the bright ones. Of the increase at the zenith, one third comes from multiple scattering and the light reflected by the ground; Section~\ref{sec:sensitivity} (\emph{Observer and sky}) measures the effect of a scattered light from half to twice the computed value.

\begin{table}
\centering
\caption{Sky background in the 2040 dusk scene, without and with the satellite light scattered by the atmosphere, in \sten{} units, in the reference scenario. Directions away from the zenith are given by their elevation. For reference, 220~\sten{} corresponds to 21.9~\masq. In parentheses, the increase in magnitudes.}
\label{tab:s10}
\begin{tabular}{p{1.6cm}rrrr}
\hline
\RaggedR Direction & \multicolumn{2}{c}{Typical air} & \multicolumn{2}{c}{Clean air} \\
 & without & with & without & with \\
\hline
\RaggedR Zenith & 560 & 738 (0.30) & 597 & 705 (0.18) \\
\RaggedR 30\dg, east & 693 & 1,248 (0.64) & 794 & 1,094 (0.35) \\
\RaggedR 15\dg, east & 688 & 1,263 (0.66) & 896 & 1,278 (0.39) \\
\hline
\end{tabular}
\end{table}

Table~\ref{tab:stars} compares, on the reference night, the number of visible satellites with the number of stars visible by the same criterion, and shows the effect of this brightening on the stars.

\begin{table}
\centering
\caption{Satellites and stars visible to the naked eye at the Chapada dos Veadeiros on the night of 7 to 8 August 2040, with 1,000,000 satellites in orbit, in the reference scenario. The stars are counted with the sky background computed with and without the satellite light.}
\label{tab:stars}
\begin{tabular}{crrrr}
\hline
Local & Solar & Visible sat. & \multicolumn{2}{c}{Visible stars} \\
time & altitude & (thousands) & with & without \\
\hline
18:59 & $-14.0\dg$ & 20.8 & 848 & 1,136 \\
19:30 & $-21.4\dg$ & 10.8 & 1,211 & 1,483 \\
20:00 & $-28.5\dg$ & 4.5 & 1,427 & 1,485 \\
00:16 & $-88.2\dg$ & 0 & 1,443 & 1,443 \\
05:32 & $-14.0\dg$ & 22.5 & 862 & 1,158 \\
\hline
\end{tabular}
\end{table}

At the dusk peak the visible satellites are 24 times more numerous than the stars visible at the same instant, and 14 times more than the 1,443 stars visible at midnight, when the sky is free of them. The light that the satellites scatter in the atmosphere reduces the number of visible stars by 25 per cent at the peak, from 1,136 to 848, and by 18 per cent half an hour later. At 20:00, with 4.5 thousand visible satellites, the loss falls to 4 per cent. The loss depends on the model of the limiting magnitude: with that of \citet{crumey2014} it is 14 to 15 per cent at the peak (Section~\ref{sec:sensitivity}, \emph{Observer and sky}).

The limiting magnitude computed direction by direction gives a count close, but not equal, to that of a fixed magnitude cut. In the 2040 dusk scene, 23.4 thousand satellites are brighter than $V=6$ after extinction, compared with 20.8 thousand visible by the criterion of this work; at dawn, 25.5 compared with 22.5 thousand.

\subsection{Comparison with Boley et al.\ (2026) on the same basis}\label{sec:boley}

To compare with \citet{boley2026}, the model was run under the conditions of their table~2: latitude 30\dg, winter, 18:00 local solar time, with the Sun 11.4\dg{} below the horizon. Their table is for 30\dg~N at the December solstice; here 30\dg~S and the dusk of 9 June 2040 were used. Table~\ref{tab:boley} shows the counts by magnitude cut.

\begin{table*}
\centering
\caption{Satellites and stars brighter than each magnitude, at latitude 30\dg, in winter, at 18:00 local solar time. The values of \protect\citet{boley2026} are those of the SpaceX constellation in the two configurations that they simulate, published to two significant figures. This work: reference scenario.}
\label{tab:boley}
\begin{tabular}{lrrrr}
\hline
Count & $V<3$ & $V<4$ & $V<5$ & $V<6$ \\
\hline
Satellites, \citet{boley2026}, 1.2 million in orbit & 59--66 thousand & 78--85 thousand & 93--98 thousand & 100--110 thousand \\
Satellites, this work, AI1 model, 1.0 million in orbit & 16,048 & 22,417 & 28,953 & 36,572 \\
Satellites, this work, 160~\msq{} sphere, 1.0 million in orbit & 31,296 & 42,984 & 53,138 & 60,802 \\
Stars, \citet{boley2026} & 56 & 180 & 500 & 1,700 \\
Stars, this work & 46 & 149 & 440 & 1,315 \\
\hline
\end{tabular}
\end{table*}

Under the same conditions and with the same fixed cut, the AI1 model gives about 40 per cent of the fraction of \citet{boley2026}: 3.7 per cent of the satellites in orbit in this work, compared with 8 to 9 per cent in theirs (37 thousand of 1,000,000 here and 100 to 110 thousand of 1,198,120 there, brighter than $V=6$). One cause is the brightness model. The sphere reflects in all directions; the flat array of this work contributes only towards observers who see its front. At a phase angle of 90\dg{} the 160~\msq{} sphere is about 3~mag brighter than the AI1 of this model, which in that geometry shows only the bus. With the 160~\msq{} Lambertian sphere in place of the AI1, the result rises to 61 thousand, or 6.1 per cent of the satellites in orbit, still below the 8 to 9 per cent of that work.

The remainder was identified by bringing the sphere calculation closer to that of \citet{boley2026}, one difference at a time, from their paper and the code they publish. Because the reference constellation already follows the maxima of the letter and the two planes per sub-shell, three differences remain: atmospheric extinction, 0.15~mag per air mass in their model and about 0.25 in this one; shell~4, which in their model receives the Sun-synchronous inclination of its altitude and stays on the terminator, and in this one drifts; and the Earth's shadow, which in their model is a cylinder, with no atmosphere. Table~\ref{tab:boleysteps} shows the cumulative effect.

\begin{table}
\centering
\caption{Percentage of the satellites in orbit brighter than each magnitude, with the 160~\msq{} sphere, as this model is brought closer to that of \protect\citet{boley2026}. Same conditions as Table~\ref{tab:boley}. Each row of this work accumulates the changes of the previous rows. The fractions of \protect\citet{boley2026} are their counts divided by 1,198,120 satellites. With a cylindrical Earth shadow the fractions change by less than 0.03 percentage points.}
\label{tab:boleysteps}
\begin{tabular}{p{3.6cm}rrrr}
\hline
\RaggedR Calculation & $V<3$ & $V<4$ & $V<5$ & $V<6$ \\
\hline
\RaggedR This work, 160~\msq{} sphere, reference scenario & 3.1 & 4.3 & 5.3 & 6.1 \\
\RaggedR \ldots with extinction of 0.15~mag per air mass & 3.5 & 4.8 & 5.8 & 6.6 \\
\RaggedR \ldots with Sun-synchronous shell~4 & 4.8 & 6.5 & 7.7 & 8.6 \\
\RaggedR \citet{boley2026}, nodes $\pm10\dg$ & 4.9 & 6.5 & 7.8 & 8.3 \\
\RaggedR \ldots with exact nodes & 5.3 & 6.9 & 8.1 & 8.8 \\
\RaggedR \citet{boley2026}, exact nodes & 5.5 & 7.1 & 8.2 & 9.2 \\
\hline
\end{tabular}
\end{table}

With the two changes, the fractions of this model are between 2 per cent below and 3 per cent above those of \citet{boley2026} with nodes within $\pm10\dg$, and between 1 and 4 per cent below with exact nodes. This model is lower in seven of the eight comparisons, and in five of them the difference is larger than the rounding of the published values, which have two significant figures. Applied one at a time to the sphere, the Sun-synchronous shell~4 raises the fraction with $V<6$ by 31 per cent, and the lower extinction by 8 per cent. The difference between the two works, once the brightness model is set aside, therefore comes mainly from the treatment of shell~4 and from the adopted extinction. At this latitude and instant, with these inputs equalised, the two calculations of geometry, shadow and brightness agree to within 4 per cent. Left unequalised were the magnitude of the Sun ($-26.74$ here and $-26.77$ in their work), the date (9 June, at 30\dg~S, here; the December solstice, at 30\dg~N, in their work), the altitude of the observer and the distribution of altitudes within each shell, which may account for the residual.

The FCC order lists 97.2\dg{} for shell~4, a value that is not Sun-synchronous between 707 and 744~km; this work follows the order in the reference scenario and treats the Sun-synchronous reading as an alternative (Section~\ref{sec:constellation}). \citet{boley2026}, who cite the SpaceX letter in which that value already appears, deliberately use the Sun-synchronous inclination of each altitude instead of the notional inclinations of the operator filings. The effect of this choice on the AI1 model is given in Section~\ref{sec:sensitivity} (\emph{Constellation}).

\section{Discussion}\label{sec:discussion}

\subsection{Comparison with the literature}\label{sec:literature}

There are two published estimates of visible satellites for constellations of about one million. \citet{hainaut2026} obtains about 2,000 satellites brighter than $V=7$ one hour after sunset according to the text (the sky maps of that work are computed with the Sun at $-21\dg$), assuming that each satellite has magnitude 5 at 550~km. \citet{boley2026} obtain about 100,000 satellites brighter than $V=6$, with a Lambertian sphere with an area--albedo product of 160~\msq. The three counts use different criteria, sites and instants, and are therefore not directly comparable.

Relative to \citet{hainaut2026}, the brightness assumption is very different: in the model of this work an AI1 seen from the front at 1,000~km has a magnitude close to 0.3 (equations~\ref{eq:panel}, \ref{eq:bus} and \ref{eq:illum}, without extinction), compared with magnitude 5 at 550~km. The constellation is also different: in his work the Sun-synchronous satellites are spread on a Walker pattern. With the satellite of \mbox{\citet{hainaut2026}} in this model, with the Sun at $-21\dg$, the condition of that work, 2.7 to 5.0 thousand satellites are brighter than magnitude 7, depending on whether extinction is included, compared with about 2,000 in his work (Section~\ref{sec:val-scatter}). The two counts therefore differ mainly through the brightness assumption. Relative to \citet{boley2026}, the comparison on the same basis is in Section~\ref{sec:boley}: with the same cut and in the same conditions the AI1 model gives about 40 per cent of their fraction, and the difference is explained by the brightness model, the treatment of shell~4 and the extinction. The two qualitative conclusions of that work hold here: there are more satellites than stars at all magnitude cuts, and the effect is largest in winter.

As for sky brightness, \citet{jangid2026} report an increase of more than 1,000 per cent near twilight, whereas Table~\ref{tab:s10} gives 32 per cent at the zenith. The two estimates measure different quantities. The one in this work is the satellite light scattered by the atmosphere, which brightens the background for an observer who sees each satellite as a point. That of \citet{jangid2026} is the direct light of all sunlit satellites above the horizon, summed and spread over the sky, that is, the background seen by an instrument that does not separate the satellites. \citet{hainaut2026} distinguishes the two, as scattered and diffuse light, and the values of his table~1, with the Sun at $-21\dg$, give for the former one tenth to one fifth of the latter.

To compare on the same basis, the direct light of the satellites was summed in this model and spread over the whole sky, throughout the 2040 dusk at the site. In the reference scenario it amounts to 118 per cent of the sky background without the satellites at the peak of the count and reaches 148 per cent with the Sun at $-17\dg$, 70 minutes after sunset; the scattered light, at the zenith, is 31 and 39 per cent at the same instants, and, between 40 and 120 minutes after sunset, it amounts to one fifth to two fifths of the direct light, both in \sten{} (the scattered light measured at the zenith, and the direct light as the mean over the whole sky). Two hours after sunset both are below 15 per cent. With a satellite resembling that of \citet{jangid2026}, with an array of 1,680~\msq, twice the area (about 400~kW), pointed 20\dg{} away from the Sun and a radiator misaligned by 5\dg, the spread direct light reaches 576 per cent of the sky background, and the scattered light 173 per cent. The denominator of the direct light is the mean sky background at the site without the satellites, at the same instant; that of the scattered light is the background at the zenith. This series is computed separately from Table~\ref{tab:s10}, and the two values at the peak differ by one percentage point (31 and 32 per cent). In the same quantity and with a similar satellite, this model thus gives an increase of several hundred per cent, a little more than half of the lower bound reported by those authors (more than 1,000 per cent). The comparison is approximate: the bands, the site, the model of the natural sky and the constellation, which in their work does not include the shells below 600~km, are different.

\subsection{Sensitivity and uncertainty}\label{sec:sensitivity}

The assumptions were first varied one at a time and then jointly. Table~\ref{tab:sens} gives the main one-at-a-time cases for the 2040 dusk scene; the complete lists are in Appendix~\ref{app:tables}, where Table~\ref{tab:sens-const} gives the constellation cases in the four reference scenes and Table~\ref{tab:sens-other} the remaining cases for the 2040 dusk scene.

\begin{table}
\centering
\caption{Sensitivity of the number of visible satellites in the 2040 dusk scene to one assumption changed at a time. Chapada dos Veadeiros, typical air; the reference count is 20,751.}
\label{tab:sens}
\begin{tabular}{p{5.3cm}rr}
\hline
\RaggedR Changed assumption & Visible & Diff. \\
\hline
\multicolumn{3}{l}{\emph{Constellation}} \\
\RaggedR Shell~4 in whole planes, nodes 1~h later & 34,536 & $+66\%$ \\
\RaggedR All planes at 18:00 $\pm$ 45~min & 25,237 & $+22\%$ \\
\RaggedR Two planes, nodes $\pm20\dg$ & 24,052 & $+16\%$ \\
\RaggedR Shell~4 Sun-synchronous & 20,239 & $-2\%$ \\
\RaggedR One sixth of the satellites in each shell & 18,946 & $-9\%$ \\
\RaggedR Shell~4 in whole planes, nodes 3--9~h later & 18,435 & $-11\%$ \\
\RaggedR Two planes, exact nodes & 15,920 & $-23\%$ \\
\multicolumn{3}{l}{\emph{Surfaces}} \\
\RaggedR Array transmits 2 per cent of the sunlight & 45,385 & $+119\%$ \\
\RaggedR Whole satellite a 160~\msq{} Lambertian sphere & 41,038 & $+98\%$ \\
\RaggedR Array transmits 1 per cent of the sunlight & 38,165 & $+84\%$ \\
\RaggedR Bus albedo 0.9 & 28,321 & $+36\%$ \\
\RaggedR Array transmits 0.1 per cent of the sunlight & 23,184 & $+12\%$ \\
\RaggedR Array albedo 0.20 & 20,832 & $+0.4\%$ \\
\RaggedR Array albedo 0.025 & 20,214 & $-3\%$ \\
\RaggedR Array with the Starlink laboratory BRDF & 18,674 & $-10\%$ \\
\RaggedR All satellites 0.65~mag fainter & 17,147 & $-17\%$ \\
\RaggedR Starlink albedos fitted to observations (0.014 and 0.18) & 17,068 & $-18\%$ \\
\RaggedR Bus a 4.5~m cube with one face to the Sun & 15,924 & $-23\%$ \\
\RaggedR No bus & 15,663 & $-25\%$ \\
\RaggedR Starlink laboratory albedos (0.009 and 0.05) & 12,270 & $-41\%$ \\
\RaggedR Laboratory BRDF and bus albedo 0.05 & 11,066 & $-47\%$ \\
\multicolumn{3}{l}{\emph{Orientation}} \\
\RaggedR Radiator 5\dg{} off the Sun line & 31,672 & $+53\%$ \\
\RaggedR Per-satellite pointing error, $\sigma=3\dg$ & 25,830 & $+24\%$ \\
\RaggedR Radiator 1\dg{} off the Sun line & 24,297 & $+17\%$ \\
\RaggedR Per-satellite pointing error, $\sigma=1\dg$ & 23,089 & $+11\%$ \\
\RaggedR Array normal 20\dg{} off the Sun, to nadir & 22,308 & $+8\%$ \\
\multicolumn{3}{l}{\emph{Observer and sky}} \\
\RaggedR Equation~(\ref{eq:mlim}) with the background constant of Hecht as given by \citet{crumey2014} & 26,616 & $+28\%$ \\
\RaggedR Limiting magnitude of \citet{crumey2014}, $\mathcal{F}=1.4$ & 25,422 & $+23\%$ \\
\RaggedR Limiting magnitude 0.5~mag fainter & 24,623 & $+19\%$ \\
\RaggedR Clean air & 22,235 & $+7\%$ \\
\RaggedR Limiting magnitude of \citet{crumey2014}, $\mathcal{F}=2$ & 21,972 & $+6\%$ \\
\RaggedR Limiting magnitude of \citet{crumey2014}, $\mathcal{F}=2.4$ & 20,748 & $0\%$ \\
\RaggedR Scattered satellite light multiplied by 2 & 19,555 & $-6\%$ \\
\RaggedR Background 0.6~mag brighter below 30\dg & 18,655 & $-10\%$ \\
\RaggedR Limiting magnitude 0.5~mag brighter & 17,955 & $-13\%$ \\
\hline
\end{tabular}
\end{table}

\emph{Constellation.} In shells 2 and 6, the spread of the nodes is the assumption that matters most: with two planes per sub-shell, the 2040 dusk count grows continuously from 15.9 thousand, with exact nodes, to 24.1 thousand, with nodes within $\pm20\dg$. In 2035, when there are satellites only in shells 1 and 2, the effect is larger: from 1.0 to 3.0 thousand. The mechanism is that of Section~\ref{sec:shells}. If shell~4 is kept on the terminator, as \citet{boley2026} assume, the effect depends on the plane scenario: in the reference one the 2040 count changes by $-2$ per cent at dusk and by $+8$ per cent at dawn; with exact nodes it falls by 15 per cent at dusk, because the 2.5 thousand satellites of that shell cease to be visible; with all planes at 18:00 it rises by 13 per cent.

In the reference scenario the nodes of shell~4 are spread out, and the shell gives about 2.5 thousand visible satellites. If its 44 planes drift together, as whole planes, the contribution depends on where they are on the date (Table~\ref{tab:sens-const}). With the nodes 3 to 9 hours later than 06:00 and 18:00, no satellite of the shell is visible, and the 2040 dusk count falls to 18.4 thousand. With the nodes 1 hour later, the planes are 15\dg{} on the night side: the satellites show the front of the array just above the Earth's shadow, 17.4 thousand of them are visible, and the count rises to 34.5 thousand. At dawn the same happens with the nodes 1 hour earlier (35.6 thousand). Averaged over the twelve positions, hour by hour, the count is 20.2 thousand at dusk and 22.1 thousand at dawn, 3 and 2 per cent below the reference: the reference scenario is equivalent to the mean over the position of the planes, but the distribution is very asymmetric. Because the planes fall behind by 3.1 hours per year, they return to the same position relative to the Sun every 3.8 years, and the peak configuration lasts a few months at a time. The rate varies from 2.95 to 3.33 hours per year within the shell, with altitude; planes created on the same date move apart by up to 0.4 hour per year, and the peak is diluted with time.

\emph{Surfaces.} The count hardly depends on the array albedo: multiplying it by eight, from 0.025 to 0.20, changes the number by 3 per cent (with 0.20 the count is lower than with 0.10, because the brighter array also increases the scattered light, which brightens the sky background). The reason is in equation~(\ref{eq:panel}). A satellite that shows the front of the array to the observer is far brighter than the limiting magnitude with any plausible albedo; a satellite that shows the rear side receives no contribution from the array, and its visibility depends on the bus. This insensitivity is a property of the diffuse-plate model with a cut-off at a phase angle of 90\dg, and not necessarily of a real satellite. The bus is the surface that decides the visibility of satellites seen from behind, and its dimensions and materials are not published. Without it the count falls by 25 per cent; with an albedo of 0.9 it rises by 36 per cent. Shape also matters: the model treats the bus as a sphere, which stands for a body of arbitrary orientation and remains visible at phase angles above 90\dg. A cube with one face to the Sun, like that of the geometric model of Fig.~\ref{fig:model}, shows no sunlit face to an observer on the other side: with it the count falls by 23 per cent at dusk and 30 per cent at dawn.

Treating the whole satellite as a 160~\msq{} Lambertian sphere, as \citet{boley2026} do, doubles the count, because the sphere remains bright for observers who see the satellite from behind. Conversely, with the BRDF measured in the laboratory on the Starlink v1.5 array \citep{fankhauser2023} in place of the diffuse plate with a glass glint, the count falls by 10 per cent. With the albedos of the array and the bus replaced by those of Starlink v1.5 (Section~\ref{sec:val-sat}), the count falls to 17.1 or to 12.3 thousand, depending on whether the albedos fitted to the observations or the laboratory ones are used. Starlink v1.5 satellites already result from brightness-mitigation measures.

The light transmitted through the array is the surface assumption that matters most and is the least well known. In the reference model the array is opaque: an observer who sees the satellite from behind receives from it only the earthshine reflected by its rear side. The SpaceX letter describes the arrays as consisting primarily of lightweight, flexible thin-film photovoltaic materials and supporting substrates \citep{tenge2026}, and arrays of that kind may let part of the light through. If the array transmits 0.1 per cent of the sunlight, scattered diffusely from its rear side, the 2040 count rises by 12 per cent; with 1 per cent it rises by 84 per cent, a little less than with the 160~\msq{} sphere; with 2 per cent, by 119 per cent. In 2035 the effect is larger: from 1.8 to 4.3 thousand visible satellites with 1 per cent. The reason is the same as for the bus: most of the sunlit satellites above the horizon show the rear of the array to the observer, and the area of the array is 28 times the cross-section of the bus. The transmittance of the AI1 array is not published, and the values tested are illustrative.

\emph{Orientation.} The radiator is perpendicular to the array by design: with the array facing the Sun, the radiator faces are edge-on to it. The reference assumption, in which the radiator receives only earthshine (Fig.~\ref{fig:model}), follows from that geometry. It ceases to hold if the pointing has an error about the vertical axis, which exposes one of the faces to the Sun. The count is very sensitive to small misalignments of the radiator, the surface with the highest albedo of the satellite (0.8) and, among those that a misalignment can expose to direct sunlight, the one with the largest area--albedo product: 128~\msq, compared with 42~\msq{} for the cell side of the array and 9~\msq{} for the bus (the rear side of the array has 168~\msq, but does not receive sunlight). With 1\dg{} of misalignment the 2040 count rises by 17 per cent; with 5\dg, by 53 per cent. The test assumes that only one face is sunlit and that half of the observers see it. With sunlight striking the face 3\dg{} from grazing, a surface that absorbs one fifth of the sunlight absorbs about 14~W~m$^{-2}$, little compared with the 550 to 780~W~m$^{-2}$ that each face must emit to reject the 175 to 250~kW of the computing load over 160~\msq{} of two faces. A misalignment of a few degrees thus matters little for cooling but increases the number of visible satellites by tens of per cent. The pointing accuracy of the AI1 is not published. None of the orientation perturbations tested reduces the count by more than 0.7 per cent (Tables~\ref{tab:sens} and \ref{tab:sens-other}): on this axis the reference scenario, with perfect pointing, is a minimum and not a central case.

To test orientations that differ from one satellite to another, each satellite received its own fixed pointing error, with two Gaussian angles of the same standard deviation, in yaw and in pitch. The increase in the count comes entirely from the radiator: with a 3\dg{} spread on the array only, the count falls by 0.7 per cent. The spread also brings the glass glint to the ground: with a standard deviation of 2\dg{} the brightest satellite brightens from magnitude 0.1 to $-2.5$, and with 3\dg{} to $-3.4$.

\begin{figure*}
\centering
\includegraphics[width=0.8\textwidth]{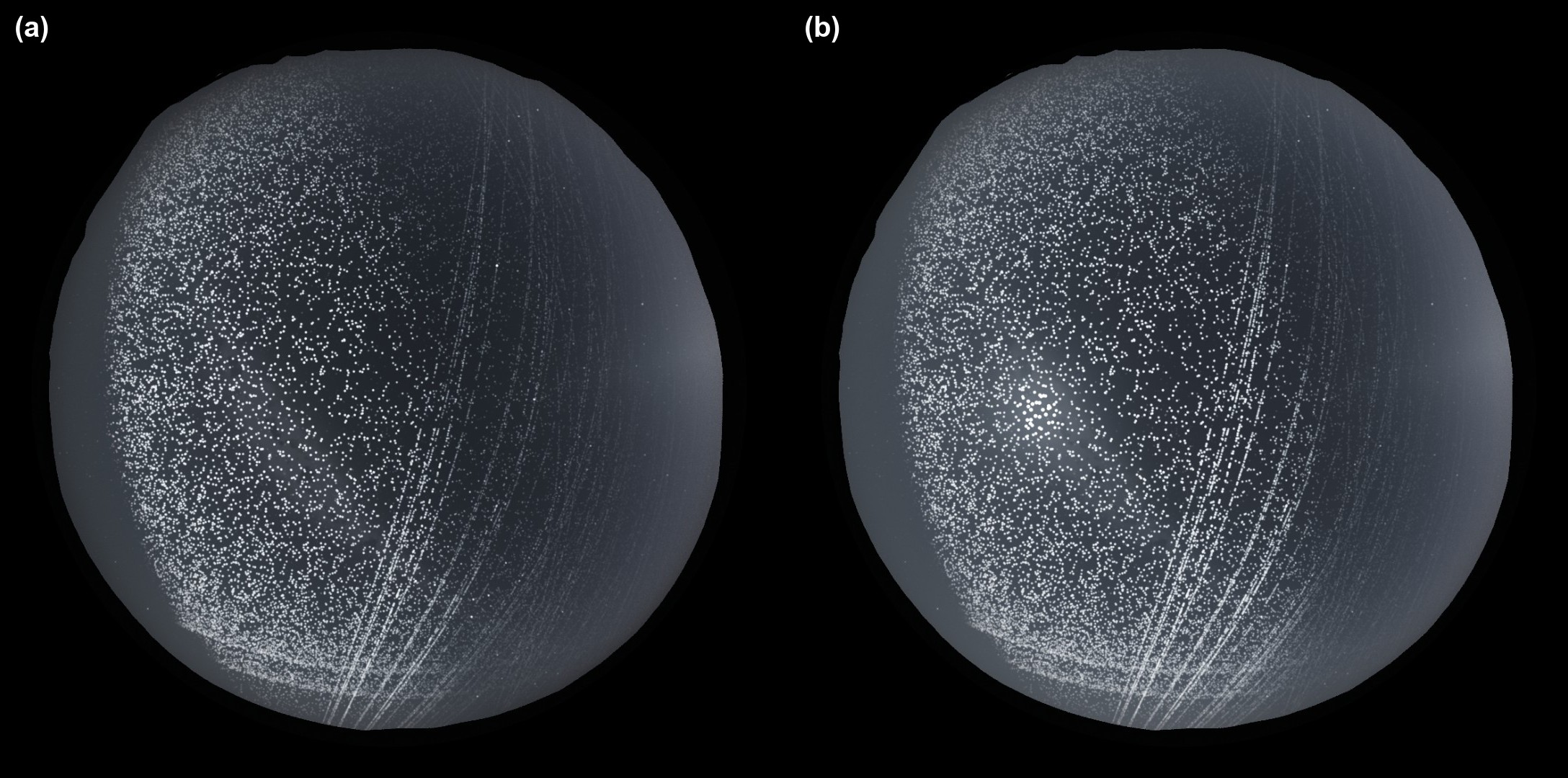}
\caption{The whole sky on 7 August 2040 at 18:59, with 1,000,000 satellites in orbit, with two pointings of the solar array: (a) exactly at the Sun, the reference scenario; (b) 20\dg{} away from the Sun, towards the nadir. In (b) the group of very bright points near the centre are satellites whose glass reflects the Sun to the observer. Same projection as Fig.~\ref{fig:allsky}, with north at the top and east on the left. The glint appears concentrated because all satellites in the model have exactly the same orientation.}
\label{fig:pointing}
\end{figure*}

The assumption that the array points exactly at the Sun rests on power generation. \citet{jangid2026} adopt a different assumption, with the array normal 20\dg{} away from the Sun, towards the nadir, as a margin for the ageing of the cells. With it the 2040 count rises by 8 per cent. The most conspicuous change, however, is a different one (Fig.~\ref{fig:pointing}). The glint leaves at twice the tilt angle of the array. With the array pointed at the Sun it returns towards the Sun and reaches only satellites around the antisolar point, which for an observer on the ground is almost entirely in the Earth's shadow. With the array 20\dg{} off, the glint leaves 40\dg{} away from the direction of the Sun and reaches the ground: a group of very bright satellites appears in the sky, as bright as magnitude $-4.9$, and the sky background at 30\dg{} elevation in the east rises from 1,248 to 1,652~\sten.

\emph{Observer and sky.} A shift of 0.5~mag in the limiting magnitude changes the count by 13 to 19 per cent. \citet{crumey2014} shows that the formula on which equation~(\ref{eq:mlim}) is based has, between 16.3 and 22.6~\masq, a curvature opposite to that of laboratory data, and fits a new limiting-magnitude model for point sources to another set of laboratory measurements. In it a field factor, written here as $\mathcal{F}$ to distinguish it from the Fresnel factor of equation~(\ref{eq:glass}), shifts the whole curve and gathers the differences between the laboratory and real observation, including the observer and the zenith extinction; the author suggests $\mathcal{F}$ between 1.4 and 2.4 and adopts 2 as typical. Because in this work the magnitude of the satellite is already attenuated by the atmosphere, the zenith extinction (0.25~mag) was added to the limiting magnitude, so as not to be counted twice. Crumey's limiting magnitude varies less with the sky background: from 22 to 19~\masq{} it falls by 1.1~mag, compared with 1.9 in equation~(\ref{eq:mlim}). With $\mathcal{F}=2$ the two curves coincide at 21~\masq{} (limiting magnitude 6.1); at 20~\masq, close to the background at the peak, Crumey's gives 5.76, compared with 5.49.

Equation~(\ref{eq:mlim}) follows equation~2 of \citet{schaefer1990}, which gives the constants of the formula of Hecht (1947) with the background brightness in nanolamberts and that of the source in foot-candles ($\log C=-9.80$ and $\log K=-1.90$, in the night-vision branch); from them come the values 7.93 and 4.316. \citet{crumey2014} transcribes the same formula with the background in cd~m$^{-2}$, and in that transcription the constant $K$, which multiplies the background brightness, is $\pi$ times smaller ($1.26\times10^{3}$ per cd~m$^{-2}$, compared with $3.96\times10^{3}$ in equation~\ref{eq:mlim}); the constant of the source is the same. With Crumey's constant the limiting magnitude is 0.5 to 1.0~mag fainter between 22 and 18~\masq, and the 2040 dusk count rises by 28 per cent, to 26.6 thousand (Table~\ref{tab:sens}); those of 2035 and 2038 rise by 43 and 29 per cent. Hecht's original paper was not consulted, and it remains open which of the two unit conversions corresponds to it. This work keeps the form of \citet{schaefer1990}, the more restrictive of the two.

With Crumey's model the 2040 dusk count changes by 0 to $+23$ per cent, depending on $\mathcal{F}$, and those of 2035 and 2038 by $-5$ to $+32$ per cent. The star count changes more: at the peak, with $\mathcal{F}=2$, 1,050 stars are visible, and the satellites are 21 times more numerous (16 to 25 times for $\mathcal{F}$ from 1.4 to 2.4), compared with 24 times with equation~(\ref{eq:mlim}). The fraction of stars hidden by the satellite light falls from 25 to 14--15 per cent, whatever the value of $\mathcal{F}$, because this model responds less to the increase in the background. \citet{crumey2014} restricts the astronomical application of the model to backgrounds darker than 18.9~\masq{} and to dark-adapted observers.

Away from the zenith, the simulated background differs from the measurements by up to 0.8~mag (Section~\ref{sec:val-sky}). With the background used in the visibility criterion 0.6~mag brighter below 30\dg{} elevation, with a linear transition to zero at the zenith, the count falls by 10 per cent; with 0.8~mag, by 14 per cent. If the sky of the site resembles that of Sacramento Peak, the counts of this work are overestimated by 10 to 14 per cent for this reason.

The scattered light of the satellites matters little for the satellite count and more for the star count. With it multiplied by 0.5, 1.5 and 2 in all directions, the 2040 dusk count changes by $+4$, $-3$ and $-6$ per cent, and the zenith sky background goes from 738 to 649, 827 and 916~\sten; the fraction of stars hidden at the dusk peak goes from 25 per cent to 14, 32 and 38 per cent. With single scattering only, without multiple scattering and without the light reflected by the ground, the count is 3 per cent higher, and the fraction of stars hidden is 19 per cent. The factor of 0.5 covers the difference from the formula of \citet{krisciunas1991}, which gives 57 to 89 per cent of the value of the module (Section~\ref{sec:val-scatter}). The satellite count is therefore little sensitive to this term; the fraction of hidden stars depends on it and on the model of the limiting magnitude.

\emph{Joint uncertainty.} One-at-a-time variations do not give the uncertainty of the count, because the assumptions interact. To measure the joint range, three axes were varied together (Table~\ref{tab:joint}): the plane scenario; shell~4, drifting or Sun-synchronous; and the satellite and observer taken together, at three levels. The level unfavourable to visibility combines the array with the Starlink v1.5 laboratory BRDF, the bus with albedo 0.05, the aligned radiator, the limiting magnitude 0.5~mag brighter and the background 0.6~mag brighter below 30\dg{} elevation. The favourable level combines the bus with albedo 0.9, the radiator 5\dg{} off alignment, the limiting magnitude 0.5~mag fainter and clean air. The last column adds to the favourable level an array that transmits 1 per cent of the sunlight. The two levels do not gather the extremes of everything that was tested: left out of the favourable one were the 160~\msq{} sphere ($+98$ per cent), the constant of Hecht as given by \citet{crumey2014} ($+28$ per cent), Crumey's limiting magnitude with $\mathcal{F}=1.4$ ($+23$ per cent), the nodes within $\pm20\dg$ ($+16$ per cent) and the array 20\dg{} off the Sun ($+8$ per cent), and, out of the unfavourable one, the cubic bus ($-23$ per cent). The 5\dg{} misalignment of the radiator, which sets the upper end, is an arbitrary stopping point.

\begin{table}
\centering
\caption{Visible satellites in the 2040 dusk scene with the assumptions varied jointly. The columns are the levels of the satellite and observer described in the text. The extreme levels are illustrative combinations, one pessimistic and one optimistic, of cases tested one at a time; they are neither bounds nor a probability distribution.}
\label{tab:joint}
\begin{tabular}{p{2.5cm}rrrr}
\hline
\RaggedR Constellation & Unfav. & Ref. & Favour. & Favour. \\
 & & & & $+1\%$ \\
\hline
\multicolumn{5}{l}{\emph{Shell 4 drifting}} \\
\RaggedR Exact nodes & 6,623 & 15,920 & 44,417 & 61,124 \\
\RaggedR Nodes $\pm10\dg$ & 7,062 & 20,751 & 44,556 & 58,385 \\
\RaggedR All at 18:00 & 9,716 & 25,237 & 46,943 & 56,700 \\
\multicolumn{5}{l}{\emph{Shell 4 Sun-synchronous}} \\
\RaggedR Exact nodes & 5,602 & 13,496 & 51,522 & 75,282 \\
\RaggedR Nodes $\pm10\dg$ & 6,094 & 20,239 & 53,336 & 71,651 \\
\RaggedR All at 18:00 & 10,792 & 28,612 & 55,292 & 67,590 \\
\hline
\end{tabular}
\end{table}

The 2040 dusk count is between 5.6 and 55 thousand; at dawn, between 5.7 and 64 thousand. That of 2035 is between 0.4 and 4.6 thousand, and that of 2038 between 2.3 and 25 thousand. With 1 per cent of light through the array, the upper end rises to 75 thousand at dusk and 79 thousand at dawn in 2040, to 6.1 thousand in 2035 and to 34 thousand in 2038; because the transmittance of the array is not published, the range is open on that side. Varying the constellation alone, with the satellite and the observer at the reference level, the 2040 dusk count is between 13.5 and 28.6 thousand in the combinations of Table~\ref{tab:joint}, and reaches 34.5 thousand with shell~4 in whole planes at the most favourable position. The satellite and observer set therefore matters more than the constellation: from the unfavourable to the favourable level the count changes by a factor of 5 to 9, and between constellation scenarios by a factor of 1.2 to 2.6. The range is not a confidence interval. It shows that the 2040 number is of the order of $10^4$, and that only measurements of the surfaces and orientation of the AI1 in orbit and the publication of the configuration of the planes can narrow it.

\subsection{Limitations}\label{sec:limitations}

The conclusions are subject to the following limitations.

\emph{Constellation.} The division of the satellites among the shells, the local time of the planes and the node tolerance are not published; the three scenarios represent possible readings of the SpaceX letter, but none of them is the real configuration. The letter also gives, for the debris analysis, a total area of 800~\msq{} per satellite, of which 100~\msq{} for bus and radiator; this work uses the AI1 figures published by \citet{spacex2026}. The constellation is idealised: no satellites raising or lowering their orbits, no failures and no brightness mitigation, and the positions along each orbit are drawn at random rather than evenly spaced as in an operating constellation (Section~\ref{sec:constellation}).

\emph{Satellite.} The reflectances are assumed; the cell side is treated as a silicon cell with glass, although the SpaceX letter describes flexible thin-film arrays; the bus is treated as a sphere, without occultation by the wings and the radiator, and the struts, the antennas and the light transmitted through the array are not included in the reference model (transmitted light is tested in Section~\ref{sec:sensitivity}, \emph{Surfaces}). The radiator, edge-on to the Sun, in fact receives half of the solar disc at grazing incidence, about 0.1 per cent of direct sunlight, a value comparable to the earthshine that the model already includes. The reflectance model was compared with photometry of Starlink v1.5 satellites, with an error of the order of 1~mag, in a consistency test that does not exercise the code of the simulation; the surfaces of the AI1 have not been measured, the bus and the radiator have no equivalent in that test, and there is no end-to-end test of the visibility criterion.

\emph{Observer.} Equation~(\ref{eq:mlim}) holds for a stationary source and a dark-adapted observer; the count does not consider that moving points are easier to notice, that very close points are hard to separate, the incomplete adaptation of the eye one hour after sunset, or the satellite light scattered inside the eye itself.

\emph{Sky and coverage.} The scattered satellite light is computed in a plane-parallel atmosphere, with the sources grouped in cells of 5.6\dg{} and the ground with a uniform albedo of 0.30, was not compared with the full model for sources below 12\dg{} elevation, and is 12 to 76 per cent above the empirical formula of \citet{krisciunas1991} applied to the same map (Sections~\ref{sec:val-scatter} and~\ref{sec:sensitivity}); the light pollution and the Milky Way come from simplified models, with no validation of their own; the direct light of the satellites too faint for the eye is not included in the background; the $V$ band is approximated by three wavelengths; the aerosol optical depth is assumed, with no local climatology. Planets, the proper motion of the stars and refraction in the apparent positions of the Sun and the stars are not included; the zodiacal light within 90\dg{} of the Sun comes from an analytical approximation, with an uncertainty of tens of per cent. The reference scenes are for one site, in August or September, on new-moon nights, one night per milestone; the latitude grid uses an ideal dark site, and at high latitudes the model does not include the aurora and has not been compared with measurements. There are no clouds and no smoke from fires, common in the region in August and September; both would reduce the counts.

\section{Conclusions}\label{sec:conclusions}

With the published dimensions of the AI1, the constellation divided according to the maxima of the SpaceX letter and the assumptions of Appendix~\ref{app:assumptions}, the simulation indicates that the full Starmind constellation, with no brightness mitigation, would place some $10^4$ naked-eye satellites in the sky of a dark tropical site, at the beginning and at the end of the night. The answers to the three questions of Section~\ref{sec:intro} are as follows.

\emph{Number of visible satellites.} At the Chapada dos Veadeiros, with the Sun 14\dg{} below the horizon and 1,000,000 satellites in orbit, 13 to 35 thousand satellites are visible at dusk, depending on the unpublished configuration of the planes of shells 2, 4 and 6 (21 thousand in the reference scenario); with 100,000 in orbit, 1.0 to 2.2 thousand are visible in the three plane scenarios (up to 3.0 thousand with nodes within $\pm20\dg$). Adding to these configurations pessimistic and optimistic combinations of the surfaces, the orientation of the satellite and the limiting magnitude, the 2040 count goes from 6 to 55 thousand, and reaches 75 thousand if the array transmits 1 per cent of the sunlight; these combinations are not bounds. The reference scenario assumes perfect pointing, and no orientation error tested reduces the count appreciably. The assumptions that matter most are the light transmitted through the array, the orientation of the radiator relative to the Sun, the brightness and shape of the bus, and the position of the planes. In the latitude grid, from 80\dg~S to 80\dg~N, the maximum ranges from zero, in the polar summer, to 30 thousand, at latitude 30\dg{} in winter.

\emph{Distribution over the sky.} The satellites concentrate in the half of the sky opposite to the Sun and below 60\dg{} elevation, and are missing near the horizon on the side opposite to the Sun, where the Earth's shadow covers them.

\emph{Duration of visibility.} At the site, in August, satellites are visible for about 2~h~20~min at each end of the night, with almost seven hours with none in between. In winter the pattern repeats from 0\dg{} to 30\dg~S; at 50\dg~S, in spring and summer, satellites are visible throughout the dark part of the night; at 80\dg, in the polar night, they are visible for all 24 hours.

Three methodological results may be useful to other studies. First, a satellite with a flat array pointed at the Sun, in a plane on the terminator, is seen from behind by an observer on the night side: the Sun-synchronous shells contribute only when the planes are displaced towards the night, and a few minutes in local time change the count by tens of per cent. Second, with the same inputs this calculation reproduces that of \citet{boley2026} to within 4 per cent, and the difference between the two works is identified: the brightness model, the treatment of the shell at 707 to 744~km, and the extinction. Third, the satellite light scattered by the atmosphere, which hides 14 to 25 per cent of the stars at the peak, depending on the model of the limiting magnitude, is a different quantity from the summed direct light reported by other works, and amounts to one fifth to two fifths of it.

The work has four main limitations: the configuration of the constellation, which the FCC order and the SpaceX letter do not settle; the surfaces and orientation of the AI1, which are assumed (the reflection law was checked only on a satellite of another type); the real terrain and light pollution of a single site; and a simplified definition of what the eye perceives. The next steps are to rerun the scenarios when the division of the satellites among the shells and the local time of the planes are published, to extend the brightness validation to large, flat satellites with published photometry, and to replace the assumed reflectances with measurements when the first AI1 satellites are in orbit.

\section*{Acknowledgements}
The simulation code, the calculations, the figures and the text of this paper were produced with generative artificial-intelligence models from Anthropic (Claude Opus 5.5 and Claude Fable 5.2, through Claude Code), under the direction and review of the author, who takes full responsibility for the content. The English text is a translation and condensation, made with the same models, of an original written in Portuguese. Such models can make errors of calculation, programming and interpretation. The results passed the checks described in Section~\ref{sec:validation}, but have not been independently reviewed, and should be read as estimates conditional on the assumptions of Appendix~\ref{app:assumptions}.

The author thanks the institutions that maintain the public data used in the simulation. The night-lights map from which the light pollution is computed (Section~\ref{sec:atmosphere}) is the night-side Earth texture of Solar System Scope (CC BY 4.0), built from NASA's Black Marble mosaic. The terrain is from NASA's Shuttle Radar Topography Mission. The star catalogue is the Yale Bright Star Catalogue \citep{hoffleit1991}.

This work received no funding. The author declares no conflict of interest.

\section*{Data Availability}
The simulation is a single self-contained WebGL2 HTML file. It is kept, with the analysis scripts, their outputs and this manuscript, in the public repository of this work (\url{https://github.com/pedropallotta/starmind}), archived on Zenodo (\url{https://doi.org/10.5281/zenodo.25068211}, all versions). The results in this paper correspond to release 1.0.0 of that repository (\url{https://doi.org/10.5281/zenodo.25068212}). The Starlink photometry used in Section~\ref{sec:val-sat} accompanies \citet{fankhauser2023}.

\bibliographystyle{mnras}
\bibliography{refs}

\onecolumngrid\par
\ifdim\dimexpr\pagegoal-\pagetotal\relax<\dimexpr3\textheight/4\relax \clearpage \fi
\raggedbottom
\appendix
\renewcommand{\theHtable}{\thesection.\arabic{table}}
\section{Assumptions of the simulation}\label{app:assumptions}

Table~\ref{tab:assumptions} lists the values adopted where the FCC and SpaceX have not published the data, with the reason for each choice.

\begin{apptable}
\caption{Assumptions of the simulation.}
\label{tab:assumptions}
\begin{tabular}{@{}p{3.3cm}p{6.2cm}p{7.4cm}@{}}
\hline
\RaggedR Item & \RaggedR Adopted value & \RaggedR Reason \\
\hline
\RaggedR Satellites per shell & \RaggedR in proportion to the maxima of the SpaceX letter, by altitude band, half of each band at each inclination & \RaggedR the letter \citep{tenge2026} gives per-shell maxima that add up to 1,198,120 for a total of 1,000,000 \\
\RaggedR Launch order & \RaggedR shells below 600~km, then 686--744~km, then 946--1,002~km & \RaggedR the higher shells depend on a disposal plan \\
\RaggedR Launch rate & \RaggedR constant between milestones (1 July 2035, 2038 and 2040) & \RaggedR the order sets the milestone deadlines on 25 November of each year; here they are reached before the scenes \\
\RaggedR Number in each scene & \RaggedR the exact number of the milestone of the year & \RaggedR the scenes represent the milestones \\
\RaggedR Altitude within the shell & \RaggedR uniform in the band & \RaggedR distribution not published \\
\RaggedR Local time of shells 2, 4 and 6 at launch & \RaggedR two planes per sub-shell, at 06:00 and 18:00, nodes within $\pm10\dg$ (reference); exact nodes and all at 18:00 $\pm$ 45~min as scenarios & \RaggedR the letter gives two planes per sub-shell, without local time or node tolerance; \citet{spacex2026} cites continuous solar power in Sun-synchronous orbit \\
\RaggedR Position along the orbit & \RaggedR random within each plane; in shells 1, 3 and 5, nodes drawn at all longitudes & \RaggedR the letter gives 30 planes per sub-shell in the 30\dg{} shells, without local time or in-plane positions \\
\RaggedR Solar array area & \RaggedR 840~\msq & \RaggedR 210~kW divided by 250~W~m$^{-2}$, both published; the area is not \\
\RaggedR Albedo of the cell side & \RaggedR 0.05 & \RaggedR reference value, of a silicon heterojunction cell with anti-reflective glass; the SpaceX letter \citep{tenge2026} describes flexible thin-film arrays, whose reflectance is not published; from 0.025 to 0.20 the count changes by 3 per cent (Section~\ref{sec:sensitivity}) \\
\RaggedR Reflection of the glass & \RaggedR Fresnel with $F_0=0.02$; Beckmann spread of 1.4\dg & \RaggedR cover treated as anti-reflective glass, also by reference (the cover of a thin-film array is not published); intrinsic width below 1\dg{} (peak unresolved in the laboratory measurement, \citealt{fankhauser2023}); the solar disc, 0.53\dg{} across, sets the minimum width of the glint; the margin for wing flatness is estimated; with a spread of 4\dg{} the count does not change (Section~\ref{sec:sensitivity}) \\
\RaggedR Albedo of the array rear side & \RaggedR 0.2 & \RaggedR material not published; the array is treated as opaque, and the light transmitted through it is tested in Section~\ref{sec:sensitivity} \\
\RaggedR Bus & \RaggedR 30~\msq{} mean cross-section, albedo 0.3; 4.5~m cube in the geometric model & \RaggedR thermal blankets and structure; dimensions not published \\
\RaggedR Radiator & \RaggedR 160~\msq{} (published), albedo 0.8, edge-on to the Sun and to the Earth & \RaggedR perpendicular to the array, as in the images published by \citet{spacex2026}, so as not to expose the faces to the Sun; coating not published. Aligned, it contributes about 0.3 per cent of the count \\
\RaggedR Proportions of the AI1 & \RaggedR wings of $32.5\times12.9$~m; radiator in two plates of $12.75\times6.3$~m & \RaggedR span (75~m), height (30~m) and areas published; widths derived from the areas \\
\RaggedR Array pointing & \RaggedR cell side always facing the Sun & \RaggedR maximises power generation \\
\RaggedR Earth albedo & \RaggedR 0.30, uniform diffuse surface & \RaggedR planetary mean \\
\RaggedR Aerosol & \RaggedR optical depth of 0.12 (typical) or 0.04 (clean) at 550~nm & \RaggedR continental air without smoke \\
\RaggedR Refractivity of air & \RaggedR 2.76 to $2.81\times10^{-4}$ at sea level (680 to 440~nm) & \RaggedR \citet{edlen1966} \\
\RaggedR Solar limb darkening & \RaggedR linear, coefficient 0.6 & \RaggedR typical value in the visible \\
\RaggedR Airglow & \RaggedR 180~\sten{} at the zenith & \RaggedR between solar minimum (145~\sten) and maximum (about 230~\sten), \citet{benn1998} \\
\RaggedR Eye height & \RaggedR 1.80~m & \RaggedR standing adult \\
\hline
\end{tabular}
\end{apptable}

\section{Complete tables}\label{app:tables}

This appendix gives the complete tables summarised in the main text: the latitude grid of Section~\ref{sec:latitude} (Tables~\ref{tab:grid} and \ref{tab:latmax}) and the sensitivity cases of Section~\ref{sec:sensitivity} (Tables~\ref{tab:sens-const} and \ref{tab:sens-other}).

\begin{apptable}
\caption{Satellites visible to the naked eye at four latitudes and three times of the year, for an ideal dark site and 1,000,000 satellites in orbit, in the reference scenario. Times are local mean solar time. The peaks are the largest values before and after solar midnight. The last two columns count only the period with the Sun below the horizon.}
\label{tab:grid}
\begin{tabular}{llrrrrr}
\hline
Latitude & Date & Dusk peak & Dawn peak & Night length & Hours with & Hours with \\
 & & & & (h) & visible satellites & none \\
\hline
0\dg & 10 Jun 2040 & 15,306 (19:00) & 14,596 (05:00) & 11.9 & 5.2 & 6.7 \\
14\dg~S & 10 Jun 2040 & 25,236 (18:35) & 23,218 (05:25) & 12.8 & 5.0 & 7.8 \\
30\dg~S & 10 Jun 2040 & 28,103 (18:15) & 29,806 (05:45) & 13.8 & 5.6 & 8.2 \\
50\dg~S & 10 Jun 2040 & 22,652 (17:35) & 25,426 (06:25) & 15.9 & 7.5 & 8.4 \\
0\dg & 6 Oct 2040 & 17,769 (18:45) & 13,573 (04:50) & 11.8 & 4.7 & 7.2 \\
14\dg~S & 6 Oct 2040 & 19,553 (18:50) & 16,570 (04:45) & 11.7 & 4.8 & 6.8 \\
30\dg~S & 6 Oct 2040 & 16,588 (19:05) & 13,350 (04:30) & 11.5 & 5.6 & 5.9 \\
50\dg~S & 6 Oct 2040 & 8,283 (19:45) & 4,618 (03:50) & 11.0 & 9.8 & 1.2 \\
0\dg & 3 Jan 2041 & 14,281 (19:05) & 16,854 (05:05) & 11.9 & 5.2 & 6.7 \\
14\dg~S & 3 Jan 2041 & 15,685 (19:35) & 15,663 (04:30) & 11.1 & 5.9 & 5.2 \\
30\dg~S & 3 Jan 2041 & 15,182 (20:15) & 14,920 (04:00) & 10.0 & 7.5 & 2.5 \\
50\dg~S & 3 Jan 2041 & 4,417 (22:25) & 2,208 (02:10) & 7.8 & 6.3 & 1.4 \\
\hline
\end{tabular}
\end{apptable}

\begin{apptable}
\caption{Largest number of satellites visible to the naked eye at the same time, and hours of the day with at least one visible satellite, by latitude and time of the year, for an ideal dark site and 1,000,000 satellites in orbit, in the reference scenario. The hours cover the 24 hours of the day, in steps of 5 minutes. The model does not include the aurora.}
\label{tab:latmax}
\begin{tabular}{lrrrrrr}
\hline
Latitude & \multicolumn{2}{c}{10 Jun 2040} & \multicolumn{2}{c}{6 Oct 2040} & \multicolumn{2}{c}{3 Jan 2041} \\
 & maximum & hours & maximum & hours & maximum & hours \\
\hline
80\dg~N & 0 & 0.0 & 23,112 & 11.4 & 25,857 & 24.0 \\
66.6\dg~N & 0 & 0.0 & 19,797 & 11.7 & 27,402 & 13.4 \\
60\dg~N & 140 & 2.1 & 18,170 & 11.7 & 26,525 & 10.2 \\
50\dg~N & 4,852 & 6.1 & 17,211 & 6.8 & 24,789 & 7.7 \\
30\dg~N & 15,088 & 7.6 & 19,970 & 5.4 & 29,739 & 5.7 \\
14\dg~N & 15,502 & 5.8 & 21,327 & 4.8 & 25,741 & 5.1 \\
0\dg & 15,306 & 5.2 & 17,769 & 4.7 & 16,854 & 5.2 \\
14\dg~S & 25,236 & 5.0 & 19,553 & 4.8 & 15,685 & 5.9 \\
30\dg~S & 29,806 & 5.6 & 16,588 & 5.6 & 15,182 & 7.5 \\
50\dg~S & 25,426 & 7.5 & 8,283 & 9.8 & 4,417 & 6.3 \\
60\dg~S & 26,427 & 10.0 & 5,693 & 9.1 & 118 & 2.0 \\
66.6\dg~S & 26,704 & 13.4 & 5,448 & 8.2 & 0 & 0.0 \\
80\dg~S & 25,219 & 24.0 & 0 & 0.0 & 0 & 0.0 \\
\hline
\end{tabular}
\end{apptable}

\begin{apptable}
\caption{Sensitivity of the number of visible satellites to the constellation, in the four reference scenes. The division of one sixth per shell exceeds the maximum of shells 1 and 2 in the SpaceX letter and is given only for comparison.}
\label{tab:sens-const}
\begin{tabular}{lrrrr}
\hline
Constellation & 2035, dusk & 2038, dusk & 2040, dusk & 2040, dawn \\
\hline
Reference scenario (two planes, nodes $\pm10\dg$) & 1,773 & 6,970 & 20,751 & 22,543 \\
Two planes, exact nodes & 977 & 5,711 & 15,920 & 22,345 \\
Two planes, nodes $\pm2.5\dg$ & 977 & 5,711 & 16,634 & 20,774 \\
Two planes, nodes $\pm5\dg$ & 1,127 & 5,964 & 18,531 & 20,604 \\
Two planes, nodes $\pm15\dg$ & 2,456 & 8,120 & 22,743 & 24,352 \\
Two planes, nodes $\pm20\dg$ & 3,006 & 8,956 & 24,052 & 25,438 \\
All at 18:00, standard deviation of 15~min & 1,382 & 6,402 & 21,055 & 26,506 \\
All at 18:00, standard deviation of 30~min & 1,958 & 7,467 & 24,115 & 27,132 \\
All at 18:00, standard deviation of 45~min & 2,175 & 7,829 & 25,237 & 27,095 \\
All at 18:00, standard deviation of 60~min & 2,134 & 7,944 & 25,238 & 26,227 \\
Reference, with Sun-synchronous shell~4 & 1,773 & 8,386 & 20,239 & 24,316 \\
Exact nodes, with Sun-synchronous shell~4 & 977 & 5,707 & 13,496 & 22,626 \\
All at 18:00 $\pm$ 45~min, with Sun-synchronous shell~4 & 2,175 & 12,484 & 28,612 & 31,623 \\
Reference, with shell~4 in whole planes, nodes at 06:00 and 18:00 & 1,773 & 8,335 & 20,161 & 23,938 \\
Reference, with shell~4 in whole planes, nodes 1~h later & 1,773 & 21,420 & 34,536 & 20,427 \\
Reference, with shell~4 in whole planes, nodes 2~h later & 1,773 & 9,698 & 21,455 & 20,432 \\
Reference, with shell~4 in whole planes, nodes 3 to 9~h later & 1,773 & 6,970 & 18,435 & 20,432 \\
Reference, with shell~4 in whole planes, nodes 10~h later & 1,773 & 6,970 & 18,435 & 22,214 \\
Reference, with shell~4 in whole planes, nodes 11~h later & 1,773 & 6,969 & 18,434 & 35,607 \\
Reference, with one sixth of the satellites in each shell & 1,773 & 7,814 & 18,946 & 19,305 \\
\hline
\end{tabular}
\end{apptable}

\begin{apptable}
\caption{Sensitivity cases for the 2040 dusk scene that are not listed in Table~\ref{tab:sens}. The reference count is 20,751.}
\label{tab:sens-other}
\begin{tabular}{lrr}
\hline
Changed assumption & Visible satellites & Difference \\
\hline
Array transmits 0.5 per cent of the sunlight & 31,363 & $+51\%$ \\
Array transmits 0.2 per cent of the sunlight & 25,483 & $+23\%$ \\
Array albedo 0.10 & 20,982 & $+1\%$ \\
Albedo of the array rear side 0.001 or 0.4 & 20,751 & $0\%$ \\
Spread of the glass glint of 4\dg & 20,744 & $0\%$ \\
Radiator albedo 0.2 & 20,696 & $-0.3\%$ \\
Radiator 3\dg{} off the Sun line & 29,304 & $+41\%$ \\
Radiator 2\dg{} off the Sun line & 27,275 & $+31\%$ \\
Per-satellite pointing error, $\sigma=5\dg$ & 27,459 & $+32\%$ \\
Per-satellite pointing error, $\sigma=2\dg$ & 24,745 & $+19\%$ \\
Per-satellite pointing error, $\sigma=0.5\dg$ & 22,015 & $+6\%$ \\
Pointing error of 3\dg{} on the array only, radiator aligned & 20,609 & $-0.7\%$ \\
Scattered satellite light multiplied by 0.5 & 21,499 & $+4\%$ \\
Scattered satellite light with single scattering only & 21,310 & $+3\%$ \\
Scattered satellite light multiplied by 1.5 & 20,103 & $-3\%$ \\
Background 0.3~mag brighter below 30\dg{} elevation & 19,629 & $-5\%$ \\
Background 0.8~mag brighter below 30\dg{} elevation & 17,881 & $-14\%$ \\
\hline
\end{tabular}
\end{apptable}

\end{document}